\documentclass[runningheads]{llncs}
\usepackage[T1]{fontenc}
\usepackage{graphicx}
\usepackage{multirow}%
\usepackage{amsmath} 
\usepackage{amssymb}
\usepackage{amsfonts}%
\usepackage{xcolor}%
\usepackage{textcomp}%
\usepackage{booktabs}%
\usepackage{algorithm}%
\usepackage{algorithmicx}%
\usepackage{algpseudocode}%
\usepackage{listings}%
\usepackage[figuresright]{rotating}
\usepackage{floatpag}
\rotfloatpagestyle{empty}

\usepackage{url}
\usepackage{multicol}
\usepackage{xspace}
\usepackage{fancyhdr}
\usepackage{color}
\usepackage{vwcol}
\usepackage{hyperref}

\usepackage{tikz}
\usetikzlibrary{arrows,backgrounds,positioning,fit,calc,decorations.pathreplacing,calligraphy,shapes,patterns}

\usepackage{pgf,pgfarrows,pgfnodes}
\usetikzlibrary{arrows,automata}
\usepackage{diagbox,xspace}
\usepackage{algorithm,algorithmicx,algpseudocode}
\usetikzlibrary{arrows.meta,positioning}
\tikzset{
  st/.style={circle,draw,thick,minimum size=11mm,inner sep=1pt,align=center,font=\small},
  lab/.style={font=\scriptsize\sffamily,align=center},
  ch/.style={circle,fill,inner sep=1.6pt},
  chl/.style={font=\small},
  w1/.style={thick},
  w2/.style={thick,dashed},
  w3/.style={thick,dotted},
  w4/.style={thick,dash dot},
  w5/.style={thick,densely dashed,gray}
}

\usepackage[font=footnotesize,skip=2pt]{caption}
\usepackage{float}

\newcommand{\defstyle}{\textbf}

\newcommand{\Abbreviation}[1]{\ensuremath{\mathrm{#1}}}

\newcommand{\WLC}{\Abbreviation{WLC}\xspace}

\newcommand{\Logicname}[1]{\ensuremath{\mathsf{#1}}}
\newcommand{\ATL}{\Logicname{ATL}\xspace}
\newcommand{\ATLs}{\Logicname{ATL^*}\xspace}
\newcommand{\CL}{\Logicname{CL}\xspace}

\newcommand{\agi}{\ensuremath{\mathsf{i}\xspace}}

\newcommand{\aga}{\ensuremath{\mathsf{a}\xspace}}

\newcommand{\cut}[1]{}

\DeclareMathOperator{\Agt}{\mathsf{Agt}}

\DeclareMathOperator{\Prop}{\mathsf{Prop}} 
\DeclareMathOperator{\Act}{\mathsf{Act}} 
\DeclareMathOperator{\act}{\mathsf{act}}

\newcommand{\Win}{\ensuremath{\mathsf{{Win}}\xspace}}

\tikzstyle{game style A}=
[
scale=0.55,
font=\footnotesize,
choice/.style={draw, circle, fill=black!100, inner sep=2.2pt}, 
choicew/.style={draw, circle, fill=black!0, inner sep=2.2pt},
choiceg1/.style={draw, circle, fill=black!15, inner sep=2.2pt},
choiceg2/.style={draw, circle, fill=black!60, inner sep=2.2pt},
location1/.style={draw, very thick, densely dotted, circle, color=black!77, inner sep=3.5pt},
location2/.style={draw, thick, circle, color=black!77, inner sep=3.5pt},
location3/.style={draw, thick, rectangle, color=black!77, inner sep=4.8pt},
location4/.style={draw, very thick, densely dotted, rectangle, color=black!77, inner sep=4.8pt}
]

\tikzstyle{game style B}=
[
scale=1.1,
font=\small,
choice/.style={draw, circle, fill=black!100, inner sep=2.4pt},
choicew/.style={draw, circle, fill=black!0, inner sep=2.4pt},
choiceg1/.style={draw, circle, fill=black!15, inner sep=2.4pt},
choiceg2/.style={draw, circle, fill=black!60, inner sep=2.4pt},
location1/.style={draw, very thick, densely dotted, circle, color=black!77, inner sep=3.7pt},
location2/.style={draw, thick, circle, color=black!77, inner sep=3.7pt},
location3/.style={draw, thick, rectangle, color=black!77, inner sep=5.1pt}
]

\tikzstyle{game style C}=
[
scale=0.4,choice/.style={draw, circle, fill=black!100, inner sep=2pt}
]

\tikzstyle{diagram style A}=
[
scale=0.6,
place/.style={align=flush center, rounded corners, font=\footnotesize, rectangle,draw=black!100,fill=black!0,thick,inner sep=3pt,minimum size=4mm}
]

\tikzstyle{coordinate style A}= 
[
scale=0.7,
domain=0:1,
xscale=5,
yscale=10
]

\newcommand{\out}{\ensuremath{\mathsf{out}\xspace}}

\newcommand{\states}{\ensuremath{\mathsf{S}\xspace}}
\newcommand{\Lb}{\ensuremath{\mathsf{L}\xspace}}

\newcommand{\powerset}[1]{\ensuremath{\mathcal{P}({#1})\xspace}}

\newcommand{\alert}[1]{#1}

\newcommand{\yin}{\ensuremath{\mathsf{Yin}\xspace}}
\newcommand{\yang}{\ensuremath{\mathsf{Yang}\xspace}}

\newcommand{\coC}{\ensuremath{\mathrm{C}\xspace}}
\newcommand{\coD}{\ensuremath{\mathrm{D}\xspace}}

\newcommand{\cgm}{\ensuremath{\mathcal{M}\xspace}}
\newcommand{\ifff}{\leftrightarrow}

\newcommand{\fo}{\varphi}

\newcommand{\fob}{\psi}

\newcommand{\atlx}{\mathord \mathsf{X}\, }
\newcommand{\atlf}{\mathord \mathsf{F}\, }
\newcommand{\atlg}{\mathord \mathsf{G}\, }
\newcommand{\atlu}{\, \mathsf{U} \, }

\newcommand{\X}{\atlx}
\newcommand{\F}{\atlf}
\newcommand{\G}{\atlg}
\newcommand{\U}{\atlu}

\newcommand{\until}{\mathsf{U}}

\newcommand{\ATLc}{\Logicname{\ATL_{c}}\xspace}

\newcommand{\coal}[1]{\langle\!\langle{\mathrm{#1}}\rangle\!\rangle}

\newcommand{\ccoal}[1]{\langle\!\langle {#1} \rangle\!\rangle_{\mathsf{c}}}

\newcommand{\strprof}{\ensuremath{\Sigma\xspace}}

\newcommand{\Plays}{\ensuremath{\mathsf{Plays}\xspace}}
\newcommand{\Hist}{\ensuremath{\mathsf{Hist}\xspace}}

\newcommand{\vadd}[1]{#1}
\newcommand{\coalc}{\ccoal}

\begin{document}

\title{Coalitional strategic abilities and coordination \\ in concurrent multi-player games}

\titlerunning{Coalitional strategic abilities and coordination}

\author{Valentin Goranko\orcidID{orcid.org/0000-0002-0157-1644}}  
\authorrunning{V. Goranko}

\institute{Department of Philosophy, Stockholm University \\ 
and School of Mathematics, University of the Witwatersrand (visiting professorship) \\ 
\email{valentin.goranko@philosophy.su.se} 
}

\maketitle             
\begin{abstract}
This paper considers multi-agent systems represented by multi-player concurrent games, where  the abilities of coalitions of agents to achieve common goals may crucially depend on their ability to coordinate on a successful (winning) joint strategy in cases where there are several such joint strategies. I illustrate and discuss the coordination problem on a running example, also with variants involving imperfect information (partial observability) and memory-based strategies, and propose a methodology for solution of that problem based on a recently developed theory of pure win-lose coordination games (\WLC-games). I then discuss an extension \ATLc of the Alternating-time temporal logic \ATL with stronger, ``coordinated'' versions of the strategic operators, claiming not only existence of a joint strategy that guarantees achievement of the coalitional goal, but also that the agents in the coalition can coordinate on such strategy without communication. \vadd{I propose formal semantics for \ATLc, explore it, and show that even in the simplest case, with perfect information and only positional strategies, most of the axiom schemes in the axiomatic system of \ATL  are no longer valid in that semantics.}     

\end{abstract}

%%%%%%%%%%%%%%%%%%%%%%
%%%%%%%%%%%%%%%%%%%%%%
\section{Introduction}
\label{sec:Introduction}
%%%%%%%%%%%%%%%%%%%%%%

\subsection*{Conceptual background and motivation}
\label{subsec:Background}

Consider a team (aka, `{coalition}') of rational agents who act by taking individual actions concurrently and independently in a common framework (the `game arena'),  generically called a \emph{multi-agent system} \cite{Wooldridge02,ShohamLeyton-Brown}, in pursuit of a common goal. Intuitively,  
a \emph{winning joint strategy} for the team for achieving that goal is a collective plan, consisting of a tuple of individual strategies such that, if each of the agents in the team follows their individual strategy, then it is guaranteed that the team's goal will be achieved, regardless of how all other agents (as well as the environment) act. 
The existence of such a winning joint strategy depends on many factors, including the system itself, the goal, and the agents' individual abilities to act. Furthermore, such a winning joint strategy need not be unique, so the agents may have to make a collective choice of which one to follow. But, then,  just having a winning joint strategy for achieving the goal -- even if such a strategy is common knowledge in the team -- may not suffice to guarantee that the team can, indeed, ensure the achievement of that goal. This is so because the agents in the team may have limited or no reliable communication before or during the actual play that could enable them to \emph{coordinate} on which strategy to follow.  A well-known example is the \emph{coordinated attack problem} \cite{Fagin95knowledge},  where the lack of reliable communication makes it impossible to make the timing of the attack (say, decided by the senior army commander) \emph{common knowledge} amongst the army commanders. Consequently, their victory cannot be guaranteed. 
 
 Thus, the problem of coordination without communication within a coalition of agents arises. 
 That problem has been explored in depth, inter alia, in the series of papers \cite{lori2017,eumas,ecai2020,GorankoKR20}, and then further in 
 the book  \cite{CoordBook2027}, where the theory of  \emph{pure win-lose coordination games (WLC games)} has been developed. I will only illustrate how to apply that theory for the purposes of the present paper, which is devoted to the question that  initially motivated those studies: \textit{When and how can a coalition of rational agents achieve coordination of the agents' individual strategies, 
 without the agents in the coalition being able to communicate?} 
 I will discuss and illustrate that question in the context of abstract \emph{concurrent game models} \cite{AgotnesGorankoJamrogaWooldridgeHEL15,BGJ15} that formally represent multi-agent systems as multi-player concurrent games and the agents' interaction in them. 
 Concurrent game models essentially represent multi-player games in extensive form where a play consists of a series of action profiles -- tuples of choices of actions, one by each player, applied concurrently or at least independently -- and the series of transitions from one state of the game to another caused by these action profiles. 
 In this context, I consider the ability of players (or coalitions of players) to make choices in order to achieve various  objectives, such as to reach a particular goal state or a set of such states (`winning region'). Some objectives are local, one-step goals, while others are long-term goals. 
 Under certain natural conditions,  such scenarios can  be respectively reduced to \WLC games \cite{GorankoKR20,CoordBook2027} where the agents aim to coordinate in a single round of making choices, 
or to repeated \WLC games \cite{ecai2020,CoordBook2027}, where agents try to coordinate gradually, in a succession of choice-making rounds.  

Various logical frameworks for modelling, analysis, and reasoning about agents' strategic interaction in  multi-agent systems and multi-player games have been proposed and studied since the late 1990s, see \cite{AgotnesGorankoJamrogaWooldridgeHEL15,BGJ15,GorankoLogics2023}.  
In particular, I will demonstrate the use of one of the most popular formal logical system for strategic reasoning in multi-agent systems, the Alternating-time Temporal Logic \ATL introduced in the late 1990s \cite{AHK-02}, for which I will introduce an extension \ATLc with stronger, ``coordinated'' versions of the strategic operators, claiming not only existence of a joint strategy that guarantees achievement of the coalitional goal, but also that the agents in the coalition can coordinate on such strategy without communication. \vadd{I will consider the formal semantics for \ATLc with perfect information and positional strategies and will demonstrate that most of the axiom schemes in the axiomatic system of \ATL  are no longer valid in that semantics.}

\subsection*{Overview and structure of the paper}
\label{subsec:Chapter overview}
Section~\ref{sec:CGMexample} presents informally a motivating example of a concurrent game model, used in the rest of the paper as a running example. Then, Section~\ref{sec:Preliminaries} provides technical preliminaries used in the paper, including a formal definition of concurrent game models, a concise presentation of  the language and semantics of  \ATL, and basics of \WLC games. 
Section~\ref{sec:coordCGM} discusses in detail the problems of coordination of winning joint strategies in concurrent game models, which are in the focus of this paper.  
In particular, it discusses the coordination problem in concurrent game models with imperfect information, as well as the role and use of memory in the strategies for solving the coordination problem.

Then, Section~\ref{sec:ATLc} outlines and illustrates with examples the extension \ATLc of the logic \ATL with added \emph{strategic coordination operators} that are stronger than the standard strategic operators. It examines the coordinated versions of the axioms and rules of \ATL and provides falsifying models for most of them in the semantics for \ATLc in CGMs with perfect information and positional strategies. 
 Lastly,  the concluding Section \ref{sec.conc} mentions some related open questions.

%%%%%%%%%%%%%%%%%%%%%%%%%%%%%%%%%%%%%%%%%%
\section{Concurrent game models intuitively:  
a motivating and running example}
\label{sec:CGMexample}
%%%%%%%%%%%%%%%%%%%%%%%%%%%%%%%%%%%%%%%%%%
%
Here I present an illustrative example of a concurrent game model, for which I will give the formal definition in the next section. 
\begin{example}
\label{Ch7:ex:robots}
~

\begin{figure}[htb] 
%[scale = 0.2]
\begin{center}
\begin{tikzpicture}[->,>=stealth',shorten >=1pt, auto, node distance=24mm,
%                    semithick]
                   thick]

  \tikzstyle{state}=[fill=white,draw=black,text=black]

  \node[state]         (0)                    {$s_0   \atop  \{ \textrm{Start} \}   $};
           \node[]       (0')   [below=1mm of 0] {} ;
         \node[]         (00)   [below=14mm of 0] {} ;
        \node[state]       (000)   [ below of=00]   {$s_3   \atop  \{ \textrm{Goal} \}   $}; 
  \node[state]         (2) [ below left of=0'] {$s_2  \atop  \{  \textrm{Temp} \}  $};
  \node[state]         (1) [ below right of=0'] {$s_1  \atop \{ \textrm{Temp}  \} $};  

 \path (0) edge   [bend left]    node {${\atop (\textsf{push}, \textsf{idle})} $} (1)

  (0) edge   [bend right, above]   node  {${\atop (\textsf{idle},\textsf{push}) \hspace{10mm}} $}  (2)  
		
   (0) edge [loop above] node {$(\textsf{idle},\textsf{idle}) \atop (\textsf{push} ,\textsf{push} )$} (0)

  (1) edge   [bend left]    node {${(\textsf{push},\textsf{push}) \atop ~ } $} (2)

  (2) edge   [bend left]    node    {$ (\textsf{push}, \textsf{idle}) \atop  (\textsf{push}, \textsf{push}) $}  (1)
  
  (1) edge [loop right, above] node {$(\textsf{idle},\textsf{idle}) \atop  ~ $} (1)     
    
  (1) edge [] node  {$ (\textsf{push}, \textsf{idle}) \atop  (\textsf{idle}, \textsf{push}) $} (000) 

(2) edge [loop left, above] node {$(\textsf{idle},\textsf{idle}) \atop  ~ $} (2)     
       
    (000) edge [loop below] node {$(\textsf{idle},\textsf{idle}) \atop $} (000)  
  
  (2) edge [swap] node  {${(\textsf{idle},\textsf{push}) \atop ~ } $}  (000);  
 
\end{tikzpicture}
\end{center}
\caption{Two robots pushing a carriage.} 
\label{Ch7:YinYang}
\end{figure}
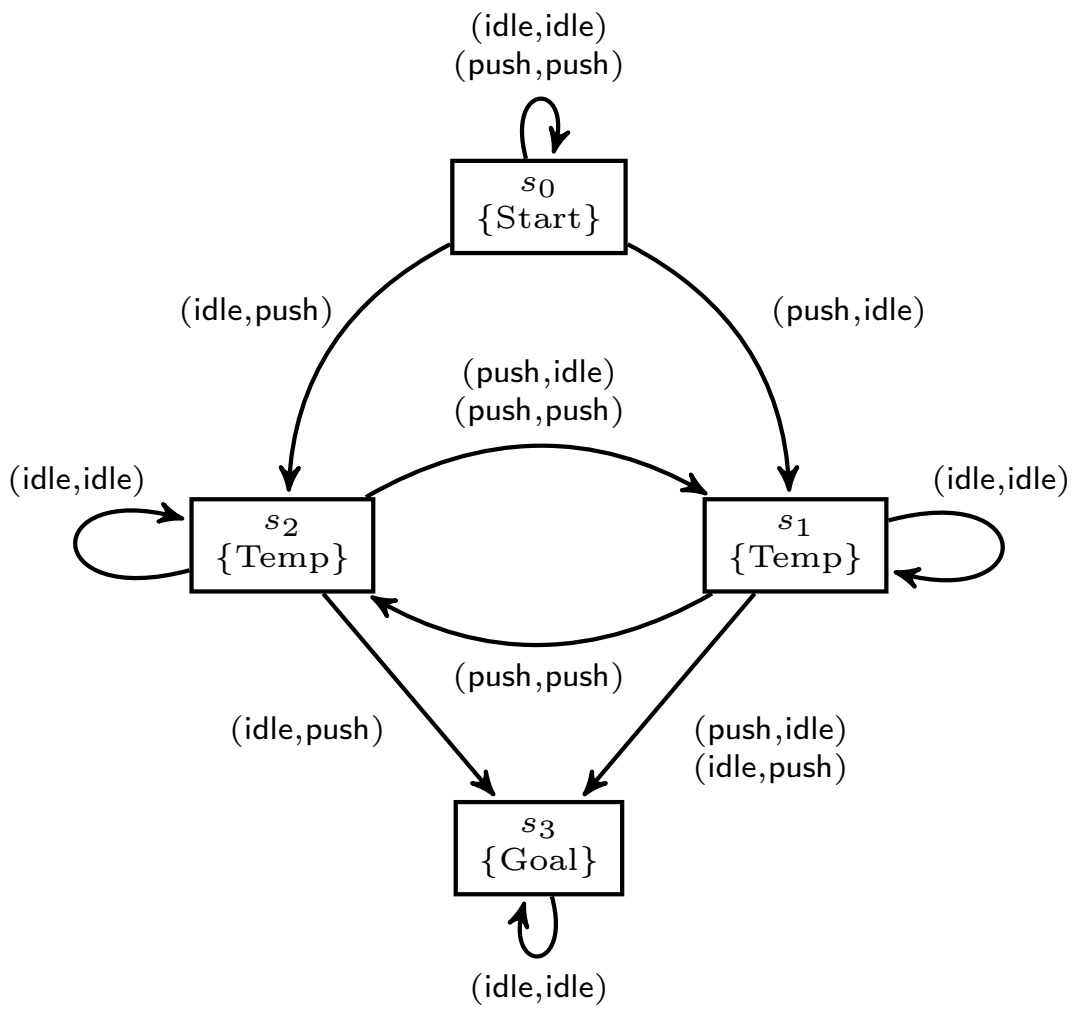

Figure \ref{Ch7:YinYang} depicts a scenario where two robots, \yin\ and \yang, simultaneously push a carriage along tracks. 
When the robots complete their actions, the carriage can be in one of four possible \emph{locations}, $s_0,s_1,s_2,s_3$, where at every location, except $s_3$, each robot has two possible actions, \textsf{push} and \textsf{idle}.
At location $s_3$ each of them has only one possible action, \textsf{idle}.
The possible transitions of the carriage between locations are represented on the figure by arrows, each labelled by a pair of actions, respectively applied by  \yin\ and \yang.  
For instance, the pair of actions (\textsf{idle},\textsf{idle}) applied at any location leaves the carriage in the same location, and so does the pair of actions (\textsf{push},\textsf{push}) when applied at location $s_0$ (as the robots push there in opposite directions, with the same force). The pair of actions (\textsf{push},\textsf{idle}) applied at location $s_0$ pushes the carriage to location $s_1$, whereas the pair of actions (\textsf{idle},\textsf{push}) applied at that location pushes the carriage to location $s_2$, etc. 
Thus, the composite effect of each pair of actions depends on the location and on which robot applies which action there. 
Lastly, each location satisfies some properties of interest for us, viz. $s_0$ is the \textsf{Start} location, 
$s_3$ is the \textsf{Goal} location, and $s_1$ and $s_2$ are  \textsf{Temp(orary)} locations.  

\end{example}

%%%%%%%%%%%%%%%%%%%%%%%%%%%%%%%%%%%%%%
\section{Technical preliminaries}
\label{sec:Preliminaries}

Here I provide technical preliminaries on concurrent game models, on 
Alternating-time Temporal Logic (\ATL), and on \WLC games.  
Further details on these can be found respectively in \cite{AgotnesGorankoJamrogaWooldridgeHEL15,BGJ15}
 and in 
\cite{GorankoKR20,CoordBook2027}.   
The reader would benefit from having a basic background in propositional classical and modal logics, though this is only essential for the understanding of the formal semantics of the strategic operators in the logics presented and discussed in Section~\ref{sec:ATLc}.

%%%%%%%%%%%%%%%%
\subsection{Concurrent game models formally and coordination in them}
\label{subsec:CGMs}

Consider a fixed finite non-empty set of players, aka 
\defstyle{agents}, 
$\Agt = \{\aga_1,\dots,\aga_n\}$. 
Subsets of $\Agt$ will also be called \defstyle{coalitions}.

The scenario in Example \ref{Ch7:ex:robots} generalises to the notion of a 
 \defstyle{concurrent game model} (CGM), 
 which is a tuple         
  \(\langle \Agt, \states, \Act, \act, \out,  \Prop, \Lb \rangle\), where:
        \begin{itemize}
        
            \item $\Agt =  \{\aga_1,\dots,\aga_n\}$ is a finite set of  \defstyle{players}, aka   \defstyle{agents}.
            
  %        \smallskip 
            \item $\states$ is a set of  \defstyle{game states}.

          \item  $\Act$ is a set of possible \defstyle{actions}. For the purpose of this work, it suffices to assume it to be finite. 

            \item  $\act:  \states \to (\Agt \to \powerset{\Act})$ -- mapping assigning at every state $s$ to every agent $\agi$ a non-empty set $\act(s,\agi)$ of   \defstyle{actions available to $\agi$ at $s$}.

For any state $s$, I denote by ${\Sigma_{s}} \subseteq \Act^{\Agt}$ the set of \defstyle{available action profiles}
-- tuples of actions, one for each agent, that are respectively available at $s$.             
            
 \item $\out: \states \to (\Act^{\Agt} -\to \states)$ is a  \defstyle{global outcome (partial) function}, assigning for every $s\in \states$ and available action profile  $\sigma \in \Sigma_{s}$, a unique \defstyle{successor (outcome) state $\out(s,\sigma)$}.
 
\item $\Prop$ is the set of  \defstyle{atomic propositions},
describing properties of states that should  be referred directly in a formal logical language. 
  
 \item $\Lb: \states \rightarrow \powerset{\Prop}$ is a \defstyle{labelling (state description) function},
assigning to each state the set of atomic propositions that are true at that state. 
         
        \end{itemize}

%%%%%%%%%%%%%%%%%%%%%%%%%%%%%%%%%%%%%%
\subsection{Plays and strategies in concurrent game models}
\label{Ch7:subsec:Plays and strategies}

For a CGM 
$\cgm = \langle \Agt, \states, \Act, \act, \out,  \Prop, \Lb \rangle$ 
and $s\in \states$, I define the following: 
        \begin{itemize}     
            \item A state $s^{\prime }$ in $\cgm$ is a
             \defstyle{successor}
             of the state $s$ if
there is an available action profile 
$\sigma = (\sigma _{1},\dots,\sigma
_{n}) \in \Sigma_{s}$ such that $s^{\prime } = \out (s, \sigma)$.

  \smallskip
The set of successors of $s$ is denoted by  \defstyle{$\mathbf{succ}(s)$}.

  \smallskip
            \item A  \defstyle{play} in $\cgm$ is 
an infinite sequence $s_{0},\sigma^{0}, s_{1},\sigma^{1}, \dots$,
where $s_{0},s_{1}, \dots$ is a sequence of states and 
$\sigma^{0}, \sigma ^{1},\dots$ is a sequence of  action profiles respectively available at 
$s_{0},s_{1}, \dots$ and such that $s_{i+1} = \out (s_{i}, \sigma^{i})$, for each $i \in \mathbb{N}$.
Given a play $\pi = s_{0},\sigma^{0}, s_{1},\sigma^{1}, \dots$, I denote by $\pi^S$ its \defstyle{state projection}  $s_{0},s_{1}, \dots$. 
The set of all plays in $\cgm$ will be denoted by $\Plays_{\cgm}$ and the set of their state projections --  by $\Plays^S_{\cgm}$.  
The set of all finite prefixes of plays ending with a state, 
 i.e., of the type  $(s_{0})$ or 
 $(s_{0},\sigma^{0}, s_{1},...,\sigma^{k-1},s_{k})$, where $k > 0$, 
 will be called \defstyle{histories of plays} and  denoted by $\Hist_{\cgm}$.

  \smallskip
      
            \item A  \defstyle{memory-based strategy}, (aka  \defstyle{perfect recall strategy}),  in $\cgm$  \defstyle{for an agent} $\mathbf{i\in \Agt}$ is 
a mapping $\strprof_{\agi}: \Hist_{\cgm} \rightarrow \Act$ 
that assigns to every history 
$h = (s_{0},\sigma^{0}, s_{1},...\sigma^{k-1},s_{k})$
an action $\strprof_{\agi}(h)$ from $\act(s_{k},\agi)$.
Intuitively, this is the action that $\strprof_{\agi}$ prescribes to $\agi$ if the current history of the play is $h$. 

Often, however, the actions of the other agents may not be observable for $\agi$. 
In such cases, a practically meaningful notion of a memory-based strategy only takes into account 
 the respective 
state projections of the histories of the play. Formally, it is defined as a mapping 
$\strprof^s_{\agi}: 
\states^{+}
\rightarrow
\Act$ 
(where $\states^{+}$ is the set of finite sequences of states in $\states$) 
that assigns to every finite sequence $s_{0},\dots,s_{k}$ 
an action $\strprof^s_{\agi}(s_{0},\dots,s_{k})$ from $\act(s_{k},\agi)$.

  \smallskip
      
A  \defstyle{positional (memoryless, no recall) strategy} for $\agi$ is one that prescribes actions only depending on the current state, i.e. where $\strprof_{\agi}(s_{0},\dots,s_{k})$ only depends on  $s_{k}$. 

  \smallskip
      
\item A  \defstyle{joint (collective) strategy in }$\cgm$  \defstyle{for a coalition of agents } $\mathrm{C}$ is a tuple of strategies $\strprof_{\mathrm{C}}=\left\{\strprof_{\agi}\right\} _{\agi\in \mathrm{C}}$.

  \smallskip
       
 \item A joint strategy $\strprof_{\mathrm{C}}$  \defstyle{enables a play $\lambda$}
 if that play can occur  as a result of the agents in $\mathrm{C}$ following their strategies in  $\strprof_{\mathrm{C}}$, whereas all other agents act in some (any) permissible way.  
I will denote the set of all plays in $\cgm$ starting at a state $s$ and enabled by the joint strategy 
$\strprof_{C}$ by $\Plays(s,\strprof_{C})$, and the set of their state projections by 
$\Plays^{S}(s,\strprof_{C})$. 
        \end{itemize}

%%%%%%%%%%%%%%%%%%%%%%%%%%%%%%%%%%%%%%%%%%
%%%%%%%%%%%%%%%%%%%%%%%%%%%%%%%%%%%%%%%%%%
\subsection{\ATL: a multi-agent logic for long-term strategic reasoning}
\label{subsec:ATL}
%%%%%%%%%%%%%%%%%%%%%%%%%%%%%%%%%%%%%%%%%%
%%%%%%%%%%%%%%%%%%%%%%%%%%%%%%%%%%%%%%%%%%

\defstyle{Alternating-time temporal logic} \ATLs, introduced in \cite{AHK-02}, formalises reasoning 
about \emph{long-term} unconditional strategic abilities of agents and coalitions in 
multi-agent systems, in particular in multi-player games. 

The full language of $\ATLs$ 
involves long-term temporal operators, the standard repertoire being `\emph{next-time}' $\atlx$, `\emph{always}' $\atlg$, and  `\emph{until}' $\atlu$. The precise meaning  of these will be given below.  
Besides, $\ATLs$ involves a generic \emph{strategic operator} $\coal{\ }$. Applied to a coalition of agents $\coC$ and a \emph{goal formula} $\fo$ it produces a formula $\coal{\coC} \fo$ formalising the following statement: 

\begin{quote}
\textsl{
The coalition $\coC$ has a joint strategy that guarantees the satisfaction of the goal $\fo$ on every  outcome play resulting from the agents in $C$ following that joint strategy.} 
\end{quote}
The language of \ATLs is formally defined as follows. It involves two sorts of formulae: 
\defstyle{state formulae}, that are evaluated at 
game states,  and \defstyle{path formulae},
that are evaluated on game plays. 
These are respectively defined by the following grammars, where 
$p \in\Prop$ and $\coC \subseteq \Agt$:
\begin{center}
\begin{tabular}{llcl}
State formulae: &  $\fo$ & $::=$ & $p \mid \top \mid \neg  \fo \mid (\fo \lor \fo)  \mid \coal{\coC}\gamma$ 
\\
Path formulae:  & $\gamma$ & $::=$ & $\fo \mid \neg\gamma \mid (\gamma\lor\gamma) \mid \X \gamma \mid \G \gamma \mid (\gamma \U \gamma)$
\end{tabular}
\end{center}
Thus, path formulae are used to formalise temporalised goals. The  connectives 
$\bot, \land, \to, \ifff$ are defined as usual. I also define $\coal{\coC} \atlf \fo$ as 
  $\coal{\coC} (\top \until \fo)$.

The full language of $\ATLs$ is very expressive, which creates both  semantic and computational problems. 
For that reason, the fragment \ATL was also introduced in \cite{AHK-02} and extensively studied since then. 
\ATL only contains state formulae, defined by the grammar: 
\[\fo ::= p \mid \neg \fo \mid (\fo \lor \fo) \mid \coal{\coC} \X \fo \mid
\coal{\coC} \G \fo  \mid \coal{\coC} (\fo \until \fo),
\]
Thus, the coalitional goals in \ATL only involve simple patterns with a single temporal operator, which will be called \emph{simple temporal goals}. 

Coalition Logic \CL, introduced in \cite{Pauly01phd,Pauly02modal}, embeds into \ATL as the fragment where the goals can only be of the type $\X \fo$, for a state formula $\fo$. 
Hereafter, I will only focus on the logic \ATL.

\medskip
The formulae of \ATLs 
are interpreted in concurrent game models. 
Hereafter I will restrict the presentation to \ATL and will only present its semantics.  
Consider a CGM 
$\cgm =  (\Agt,\states,\Act,\act,\out,\Prop,\Lb)$.   
\defstyle{Truth of an \ATL-formula $\fob$ at a state $s$ in $\cgm$}, denoted     
${\cgm,s \models\fob}$, is defined by structural induction on formulae. 
The propositional cases are standard, as expected, and the only essentially new clauses are those for the strategic operators. They all follow the same pattern,  which is the semantic clause for $\coal{}$ in \ATLs: 

\begin{quote}
$\cgm,s \models\coal{C}\gamma $ iff there exists a joint strategy 
$\strprof_{C}$  for $C$ such that $\gamma$ is true on 
every play in $\Plays^S(s,\strprof_{C})$, i.e., every state projection of a play in $\cgm$ starting at $s$ and enabled by $\strprof_{C}$. 
\end{quote}

Note that considering only positional strategies suffices for the semantics of \ATL, whereas 
for the full \ATLs, memory-based strategies only taking into account the state projections of the plays suffice (cf. \cite{BGJ15,TLCSbook}). 
 The specific clauses for the 
 temporal operators defining the goal $\gamma$ are as follows, where $s_{0}=s$ (with a slight abuse, using the same letters $s, s_0,s_1$, etc, as the states in the running example): 

 \begin{itemize}
   \item  {$\cgm,s\models
\coal{C}\atlx \fo $} iff there exists a joint strategy
$\strprof_{C}$  such
that $\cgm, s_{1}\models\fo$ for every state projection of a play
$s_{0},s_{1},... \in \Plays^S(s,\strprof_{C})$. 

\item  {$\cgm,s\models
\coal{C}\atlg \fo $} iff there exists a joint strategy 
$\strprof_{C}$  such
that $\cgm, s_{i}\models\fo $ for every state projection of a play 
$s_{0},s_{1},... \in \Plays^S(s,\strprof_{C})$ 
and $i\geq 0$.

\item {$\cgm,s\models\coal{C} (\fob \atlu \fo) $} iff
there exists a joint strategy  $\strprof_{C}$ 
such that for every state projection of a play 
$s_{0},s_{1},... \in \Plays^S(s,\strprof_{C})$ 
there is $i\geq 0$ for which $ \cgm,s_{i}\models\fo$ 
and 
$ \cgm,s_{j}\models\fob$ 
for all $j$ such that $0\leq j<i$.
\end{itemize}

%%%%%%%%%%%%%%%%
\subsection{Win-lose coordination games (\WLC games)}
\label{subsec:WLC games}

Informally, a \emph{pure win-lose coordination game} $G$ is a normal form  game 
with players $\{1,\dots,n\}$ whose available \emph{choices} (\emph{moves}, \emph{actions}) are given by  sets $\{C_i\}_{i\leq n}$. 
By `pure' coordination game I mean that in every outcome each player receives the \emph{same} payoff, and `win-lose' indicates that the only possible payoffs are `win' (1) and `lose' (0).
The set of \emph{winning choice profiles} 
is represented by an $n$-ary \emph{winning relation} $W_G$.
In this  framework such games are formally defined as \emph{relational structures},  
instead of using the standard way of representing them as \emph{$n$-dimensional matrices}.
This approach has several technical advantages for the theory and methodology of \WLC games, 
developed in \cite{lori2017,eumas,ecai2020,GorankoKR20,CoordBook2027}. 
The formal definitions follow.

\begin{definition}\label{Chapter2:def:WLC games}
An $n$-player \defstyle{win-lose coordination game (\WLC game)}
is a relational structure $G=(A,C_1,\dots,C_n,W_G)$ where 
$A$ is a finite, non-empty domain of \defstyle{choices} and 
each $C_i\neq\emptyset$ is a subset of $A$, also regarded as a unary predicate in $A$, representing the choices of player $i$ and the sets $C_i$ cover $A$, that is, $C_1\cup\cdots\cup C_n=A$. 
For technical convenience, and for compliance with \cite{GorankoKR20}, these sets will be assumed to be pairwise disjoint. 
A tuple $\sigma\in C_1\times\cdots\times C_n$ is called a \defstyle{choice profile}
in $G$. 

$W_G$ is an $n$-ary \defstyle{winning relation}
over $A$, such that $W_G\subseteq C_1\times\cdots\times C_n$. 

The choice profiles in $W_G$ are the \defstyle{winning choice profiles}. 

The complementary to $W_G$ relation $L_{G} := (C_1\times\cdots\times C_n)\setminus W_G$ is the \defstyle{losing relation of $G$}. 
Any choice profile $\sigma\in L_G$ is \defstyle{losing}. 

%\item 
The \defstyle{complementary game of $G$} is the game $\overline{G}:=(A,C_1,\dots,C_n,L_G)$. 

\item Let $A_i\subseteq C_i$ be non-empty, for each $i\leq n$. \!\! The
\defstyle{restriction} of $G$ to $(A_1,\dots,A_n)$ is the game\hspace{-3mm}  
\[G\upharpoonright (A_1, \dots, A_n):=(A_1\cup\cdots\cup A_n,\,A_1,\dots,A_n,\,W_G\cap (A_1\times\cdots\times A_n)).\] 
% 

%\item 
For every choice $c\in C_{i}$ of a player $i$, the \defstyle{winning extension of $c$ in $G$}
is the set $W^i_{G}(c)$ of all tuples 
%
%\[
$\tau\in C_1\times\cdots\times C_{i-1}\times C_{i+1} \times\cdots\times C_n$  
%\] 
%
such that the choice profile obtained from $\tau$ by inserting $c$ to the $i$-th position is winning.
 
%\item 
A choice $c\in C_{i}$  of player $i$ is \defstyle{surely winning}
(resp.,  \defstyle{surely losing}), if 
it is guaranteed to produce a winning 
(resp.,  losing) choice profile regardless of the choices of the other players.  
Thus, $c$ is a surely winning choice iff 
%\[
$W^i_{G}(c)=C_1\times\cdots\times C_{i-1}\times C_{i+1}\times\cdots\times C_n.$
%\] 
Similarly, $c$ is surely losing iff $W^i_G(c)=\emptyset$. 
I will often omit  ``surely'' and simply refer to losing and winning choices. 
 
\end{definition}

The $n$-ary winning relation $W_G$ of an $n$-player \WLC game $G$ defines a \emph{hypergraph} on the set of all choices. 
A visual representation of the hypergraph corresponding to a \WLC game $G$, called the \emph{game graph of $G$},  is given as follows. The choices of each player are displayed as columns of nodes starting from the choices of player 1 on the left and ending with the column with choices of player $n$. Then, the winning relation consists of lines that go through precisely one choice of each player.
Thus, the game graphs of two-player \WLC games are simply \emph{bipartite graphs}.
Some examples of 2-player game graphs are given below.

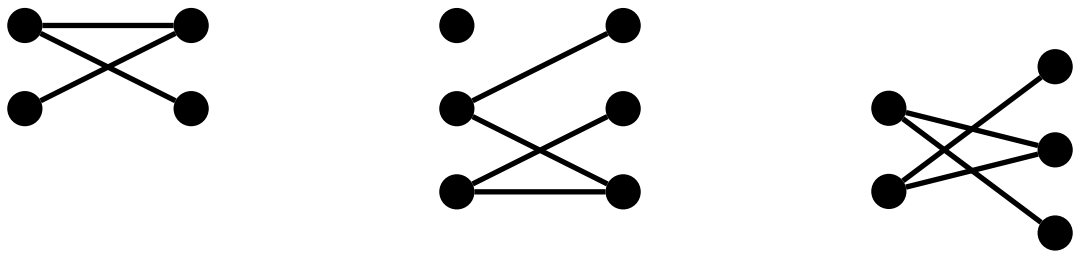
\begin{center}
%Ex1
		\begin{tikzpicture}[game style A] 
  \node at (0,2) [choice] (s0) {}; \node at (-2,2) [choice] (s4) {}; \node at (0,  1) [choice] (s1) {}; \node at (-2, 1) [choice] (s3) {};  
	\node at (-2, -0.5) (s2) {}; 
\draw[line width=1pt] (s4)  -- (s0); 
\draw[line width=1pt] (s4) to (s1);  
 \draw[line width=1pt] (s3) to (s0);
		\end{tikzpicture}  
\qquad
\qquad
%Ex2
\begin{tikzpicture}[game style A] 
\node at (0, 1) [choice] (y3) {}; 
	\node at (0,3) [choice] (y5) {}; \node at (-2,  2) [choice] (y1) {};  
\node at (-2,1) [choice] (y4) {}; 
    \node at (-2,3) [choice] (y6) {}; \node at (0,2) [choice] (y0) {}; 
  \node at (-2,0.5) (y2) {};
 \draw[line width=1pt] (y4) to (y3);  
\draw[line width=1pt] (y4) to (y0); 
	\draw[line width=1pt] (y1) -- (y5);
	\draw[line width=1pt] (y1) to (y3);
\end{tikzpicture} 
\qquad
\qquad
%
%Ex3
%
 \begin{tikzpicture}[game style A]  
    \node at (0,7) [choice] (r4) {}; 
  \node at (0,5) [choice] (r1) {}; 
  \node at (-2,6.5) [choice] (r3) {};
 \node at (-2,  5.5) [choice] (r2) {}; \node at (0,  6) [choice] (r0) {};  
        \draw[line width=1pt] (r2) -- (r0); 
  \draw[line width=1pt] (r2)  -- (r4);
\draw[line width=1pt] (r3) --  (r1);  
    \draw[line width=1pt] (r3) to (r0);  
  \end{tikzpicture}  
%\qquad
%
\end{center}

In the game graph on the left, the top choice of each player is surely winning, and so is the middle choice of the right player in the game graph on the right, whereas the top choice of the player on the left in the middle game graph is surely losing and there are no surely winning choices in that game. 

And, here are some examples of 3-player game graphs, where some of the winning profiles are given by dashed lines to help the visual understanding.  
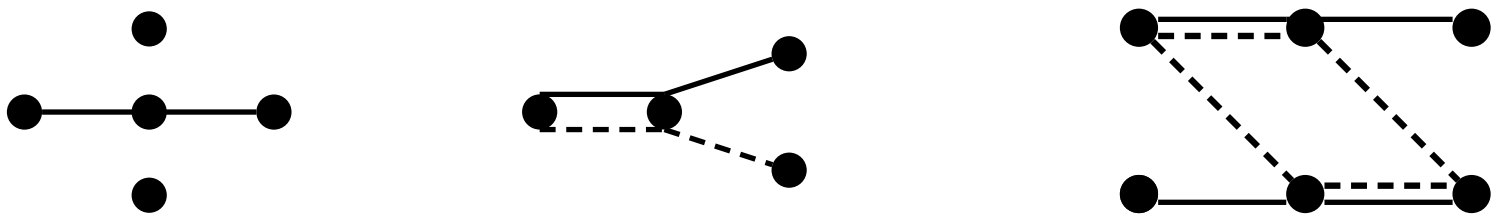
\begin{center}
%
%Ex4
  \begin{tikzpicture}[game style A] 
  \node at (1.5,  3) [choice] (s1) {}; 
  \node at (1.5, 2) [choice] (s2) {}; 
  \node at (1.5,  4) [choice] (s3) {}; 
 \node at (3,  3) [choice] (s4) {};  
\node at (0, 3) [choice] (s5) {};
    \draw[line width=1pt] (s4)  --  (s5);  
    \end{tikzpicture} 
\qquad
\qquad
%Ex5
\begin{tikzpicture}[game style A]
  \node at (0,  1) [choice] (s0) {}; 
  \node at (1.5,1) [choice] (s2) {}; 
  \node at (3,1.7) [choice] (s3) {}; 
  \node at (3,  0.3) [choice] (s1) {}; 
  \node at (4,0) (s4) {};
        \draw[line width=1pt] (s0.north) to (s2.north); 
    \draw[densely dashed,  line width=1pt] (s0.south) to (s2.south); 
    \draw[line width=1pt] (s2.north)  --  (s3);  
\draw[densely dashed,  line width=1pt] (s2.south)  -- (s1);
\end{tikzpicture} 
\qquad
\qquad
%
%Ex6
%
\begin{tikzpicture}[game style B]   
    \node at (6, 2) [choice] (y1) {};  
	\node at (5,  3) [choice] (y5) {}; 
	\node at (4,  2) [choice] (y4) {};
\node at (4, 3) [choice] (y0) {}; 
\node at (4,2) [choice] (y4) {}; 
\node at (6, 3) [choice] (y2) {}; 
		\node at (5, 2) [choice] (y3) {}; 
    \draw[line width=1pt] ([yshift=-0.5mm]y4.east) to ([yshift=-0.5mm]y3.west);  
\draw[densely dashed, line width=1.2pt] ($(y0.east)-(0pt, 0.5mm)$) to ($(y5.west)-(0pt, 0.5mm)$);  
    \draw[line width=1pt] ($(y0.east)+(0pt,  0.5mm)$) to ([yshift=0.5mm]y5.west);
\draw[line width=1pt] ([yshift=-0.5mm]y3.east) --  ($(y1.west)-(0pt, 0.5mm)$); 
\draw[densely dashed,  line width=1.2pt] ($(y3.east)+(0pt,0.5mm)$) to ($(y1.west)+(0pt,  0.5mm)$); 
 \draw[line width=1pt] ([yshift=0.5mm]y5.west) to ([yshift=0.5mm]y2.west);  
\draw[densely dashed,  line width=1.2pt] (y0) to (y3); 
        \draw[densely dashed,  line width=1.2pt] (y5) to (y1); 
\end{tikzpicture}  
\end{center}

%%%%%%%%%%%%%%%%%%%%%%%%%%%%%%%%%%%%%%
\section{Existence and coordination of winning joint strategies}  
\label{sec:coordCGM}

%%%%%%%%%%%%%%%%%%%%%%%%%%%%%%%%%%%%%%%%%%
\subsection{The coordination problem in concurrent game models}
\label{sec:CGM-coordination}
%%%%%%%%%%%%%%%%%%%%%%%%%%%%%%%%%%%%%%%%%%

The question whether a team of agents can guarantee achievement of a long-term goal can be formalised as the question whether that team has a \emph{winning joint strategy}, that is, a joint strategy to guarantee achievement of that goal regardless of how all other agents act. Goals can be simple, like \emph{reachability}: eventually reaching a ``good/winning'' state, or a region of states; or \emph{safety}: avoiding a ``bad/losing'' state or region. But, there are also more complex goals, like, e.g., reaching a certain state infinitely often during the play, or reaching each of several designated states, etc. 
Depending on the nature of the goal, a positional strategy may suffice whenever there is any winning strategy, but that may not always be the case. For instance, positional strategies suffice when the goal is of type safety, or reachability, or even infinitely repeated reachability\footnote{More generally, positional strategies suffice for all \ATL-definable goals, and even for all  so called ``parity objectives''  cf. e.g. \cite{EmersonJutla1991,TLCSbook}.}. However, if the goal is to reach each of two or more different states, then generally some memory is needed to remember which of these states have already been reached, so as to avoid entering a loop where only some of them ever get visited.  

As discussed in the introduction, however, in practical terms the question often is not just about existence of \emph{any} winning joint strategy for the team of agents, but about the existence of a \emph{winning joint strategy on which the agents can coordinate} without any prior, or real time, communication.

Let us now consider that question from the perspective of coordination, illustrated in the context of Example \ref{Ch7:ex:robots}. Consider the goal of moving the carriage to the \textsf{Goal} location $s_3$. Clearly, neither of the robots alone can guarantee the achievement of that goal from any other location. But, what about both robots joining forces to act as a team? Still, they do not have a ``winning action profile'' (here, a pair of actions) that guarantees achievement of that goal from location $s_0$, but they do have such an action profile from each of the locations $s_1$ and $s_2$. Yet, there is an essential difference: at location $s_2$ there is only one such winning action profile, viz. (\textsf{idle},\textsf{push}), whereas at  location $s_1$ there are two such winning action profiles, viz. (\textsf{idle},\textsf{push}) and (\textsf{push},\textsf{idle}). Thus, the problem of the two robots being able to coordinate on any of these action profiles becomes crucial.

More generally, we are interested not just in one-step coordination, but in coordination on entire strategies that would  \emph{eventually} achieve the goal. 
For instance, in the context of our Example \ref{Ch7:ex:robots}, the question becomes whether two robots can coordinate on a joint strategy that would guarantee \emph{eventually} reaching the \textsf{Goal} location $s_3$  from the current location. That is clearly the case if the current location is $s_3$ (then the goal is already reached), or $s_2$, where the robots can coordinate on any pair of strategies that prescribe to the robots  the pair of actions (\textsf{idle},\textsf{push}) at that location and any available actions at any other location. However, if the current location is $s_1$ the question remains so far non-trivial (we will get back to it soon), \vadd{whereas if the current location is $s_0$, the answer seems to be {No}: the robots do not have a coordinated joint strategy that guarantees reaching the  \textsf{Goal} location,  as they have no guaranteed coordination on actions at $s_0$ that would even enable them to move the carriage out of that location.  However, we will revisit this question later, in Section \ref{subsec:ATLexamples}, to see that this answer may be incorrect.}

The question of whether and how a coalition of agents can coordinate on a strategy to achieve their coalitional goal  in a concurrent game model has not yet been systematically explored in the literature on strategic reasoning in multi-agent systems. The present paper takes first steps in addressing it.

This question can be phrased in terms of \WLC games\footnote{
This was the initial motivation for developing the theory of \WLC games in \cite{lori2017,GorankoKR20}.} that can be associated with each state of the model. 
In our Example \ref{Ch7:ex:robots}, if we consider one-step coordination, of actions only, then for each of these games the winning relation consists of those pairs of actions that cause a transition to the location $s_3$. 
In these terms, the \WLC game at location $s_0$ cannot be won because its winning relation is empty, whereas  the \WLC game at location $s_2$ is readily solved, as there is only one winning pair of choices. 
 As for the \WLC game at location $s_1$, the question of coordination becomes non-trivial. Unless there are some additional features or considerations that can help the robots to coordinate---e.g. if they can communicate, or if they have some already agreed upon convention on who should push with priority---that one-step coordination game is not solvable by any of the pure rationality principles considered in \cite{GorankoKR20}. In fact, in the terms of that theory, the game is ``structurally unsolvable''.  
 
However, if we consider the goal of reaching location $s_3$ not as an immediate goal, but as a \emph{long-term goal}, then the analysis changes substantially. Then the problem can be modelled as a problem of \emph{gradual coordination in repeated \WLC games}, studied in  \cite{ecai2020}. 
 It has an easy solution from location $s_1$: in the first round each robot applies \textsf{push}, which moves the carriage to location $s_2$, from which they can apply the pair of actions (\textsf{idle},\textsf{push}) to achieve the goal. Note, however, that even the repeated \WLC game at  location $s_0$ remains structurally unsolvable. 

 \medskip
In summary, there are two related, but different, perspectives on agents' strategic coordination: 
 \begin{enumerate}
\item \emph{local}, one-step coordination on actions, 
\item \emph{long-term} coordination on strategies.   
\end{enumerate}

 Clearly, the latter subsumes the former and, in fact, it can also be treated as repeated local coordination. Both perspectives make good sense in the context of the problem studied here. The global perspective relates more directly to that problem, but it is also practically less feasible, because in any given CGM each agent may generally have a number of successful (winning) strategies that is exponential in the number of states when only positional strategies are considered, or even infinite in the general case of memory-based strategies. Thus, regarding strategies as choices in a \WLC game would produce a very large finite (or, even infinite) such game and coordinating in such games may be unfeasible. On the other hand, reducing the global strategy coordination to a (possibly infinite) sequence of local coordination steps raises a number of  new questions and challenges. 
The main one is:  how should agents decide on what actions to coordinate at each step, if they have a  choice, given that these joint actions may not reach the goal yet in the outcome state, so these  collective choices cannot be treated as winning (or, losing) choice profiles yet? In particular, when and how can the local coordinations be composed into one global  coordination on strategies? It seems that coming up with an additional \emph{ joint memory-based coordination strategy} is needed, too, and the questions of how to define and how to design such strategies are yet to be explored.  I will get back to these issues in Section \ref{subsec:ATLc}, where I  discuss the formal semantics of the extension of \ATL with coordinated versions of the strategic operators. 

%%%%%%%%%%%%%%%%%%%%%%%%%%%%%%%%%%%%%%%%%%
\subsection{On the coordination problem in concurrent game models with imperfect information}
\label{sec:CGM-coordination with imperfect information}
%%%%%%%%%%%%%%%%%%%%%%%%%%%%%%%%%%%%%%%%%%

The discussion so far has implicitly assumed that all agents have {complete information} about the structure of the game (the game model) and {perfect observability} on the current states throughout the play of the game. This is often not the case. An agent may have only \emph{incomplete information} about the various components of the game itself, e.g., the state space, the available actions to other agents at different states, etc, as well as \emph{imperfect information} about what is happening in the play and, in particular, about the current location, due to \emph{partial observability}.  I will not discuss the former here, as it is generically reducible to the latter (cf. e.g., \cite{OR2}) which is typically modelled by a relation of  \emph{indistinguishability between states} associated with that agent. For instance, Figure \ref{Ch7:YinYang2} represents a modification of Example \ref{Ch7:ex:robots}, where the robot $\yin$ cannot distinguish between the locations $s_1$ and $s_2$, indicated with the dashed line between these states. 

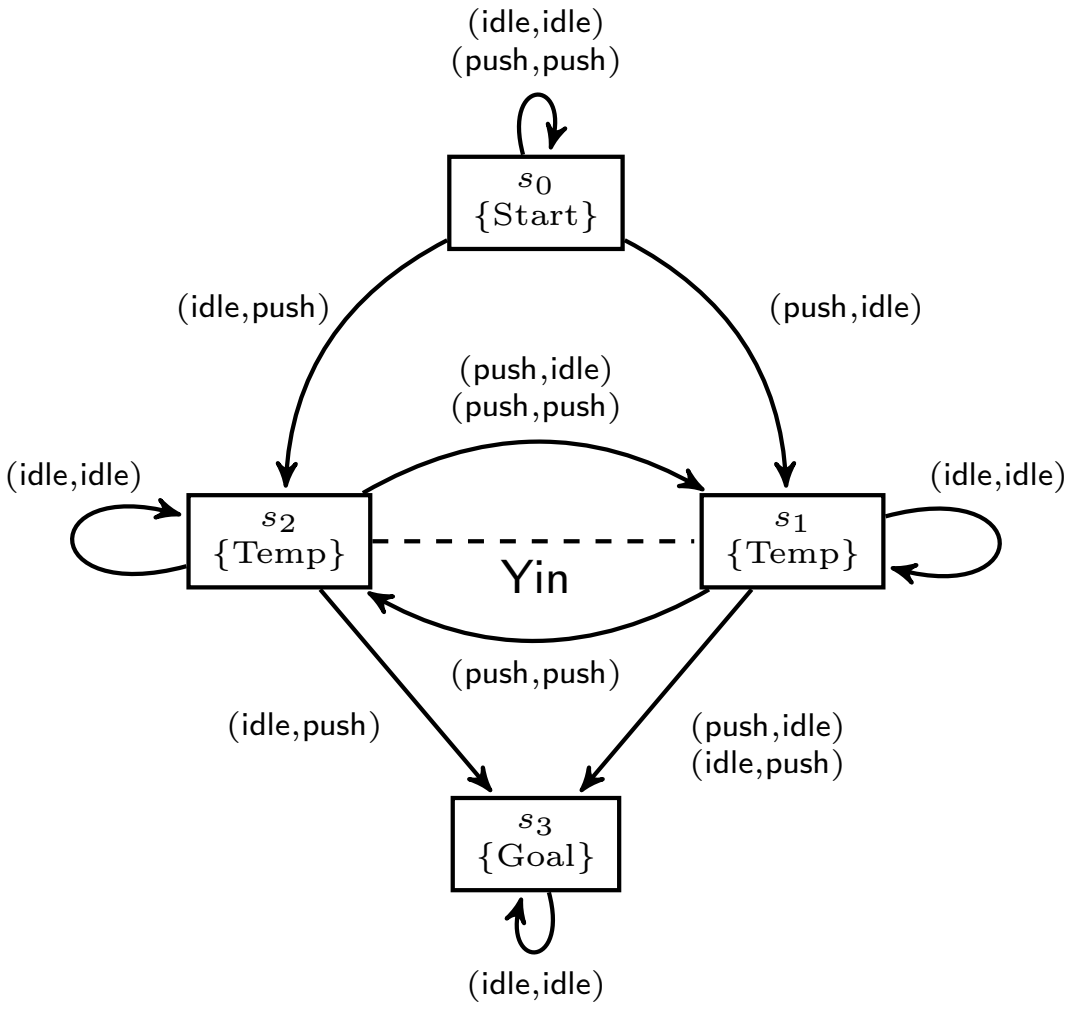
\begin{figure}[htb] 
%[scale = 0.2]
\begin{center}
\begin{tikzpicture}[->,>=stealth',shorten >=1pt, auto, node distance=24mm,
%                    semithick]
                   thick]

  \tikzstyle{state}=[fill=white,draw=black,text=black]

  \node[state]         (0)                    {$s_0   \atop  \{ \textrm{Start} \}   $};
           \node[]       (0')   [below=1mm of 0] {} ;
         \node[]         (00)   [below=14mm of 0] {} ;
        \node[state]       (000)   [ below of=00]   {$s_3   \atop  \{ \textrm{Goal} \}   $}; 
  \node[state]         (2) [ below left of=0'] {$s_2  \atop  \{  \textrm{Temp} \}  $};
  \node[state]         (1) [ below right of=0'] {$s_1  \atop \{ \textrm{Temp}  \} $};  

 \path (0) edge   [bend left]    node {${\atop (\textsf{push}, \textsf{idle})} $} (1)

  (0) edge   [bend right, above]   node  {${\atop (\textsf{idle},\textsf{push}) \hspace{10mm}} $}  (2)  	
  
  (0) edge [loop above] node {$(\textsf{idle},\textsf{idle}) \atop (\textsf{push} ,\textsf{push} )$} (0)  
   	
  (1) edge   [bend left]    node {${(\textsf{push},\textsf{push}) \atop ~ } $} (2)

  (2) edge   [bend left]    node    {$ (\textsf{push}, \textsf{idle}) \atop  (\textsf{push}, \textsf{push}) $}  (1)
  
  (1) edge [loop right, above] node {$(\textsf{idle},\textsf{idle}) \atop  ~ $} (1)     
    
  (1) edge [] node  {$ (\textsf{push}, \textsf{idle}) \atop  (\textsf{idle}, \textsf{push}) $} (000) 

(2) edge [loop left, above] node {$(\textsf{idle},\textsf{idle}) \atop  ~ $} (2)     
       
  (000) edge [loop below] node {$(\textsf{idle},\textsf{idle}) \atop $} (000)  
  
  (2) edge [swap] node  {${(\textsf{idle},\textsf{push}) \atop ~ } $}  (000);  
  
  \draw [-, dashed] (2) to  node [auto, swap] {\yin} (1);      

\end{tikzpicture}
\end{center}
\caption{Two robots pushing a carriage, with partial observability by \yin.} 
\label{Ch7:YinYang2}
\end{figure}

This makes the analysis more subtle, because the notion of a strategy for $\yin$ now needs to be strengthened to a \defstyle{uniform strategy}, cf. \cite{AgotnesGorankoJamrogaWooldridgeHEL15,BGJ15}.  
For the general case of memory-based strategies, a strategy is uniform if it prescribes to the agent the same action at two histories that are indistinguishable for the agent, in terms of that agent's partial observability of the states and action profiles respectively occurring in these histories. \vadd{I will not go into precise technical details here on observational indistinguishability and equivalence of histories for agents, as they are not necessary for the purpose of the present paper, but will only refer the reader interested in these details to \cite{AgotnesGorankoJamrogaWooldridgeHEL15,BGJ15}.}    
In particular, a \defstyle{uniform positional strategy} is one that prescribes to the agent the same action at all states that are indistinguishable for the agent. 

 Clearly, only uniform strategies are practically executable by the agent. 
In our modified example, uniformity of a positional strategy for the robot $\yin$ means that it must prescribe the same action at the  locations $s_1$ and $s_2$. 

On the one hand, that seems to make the problem of designing such a strategy that is guaranteed to succeed from  location $s_1$ more difficult. Indeed, the one described earlier does not work now, because it first prescribes to $\yin$ the action \textsf{push} at location $s_1$ and then the action \textsf{idle} at location $s_2$, which makes it non-uniform. In fact, it is easy to see that there is no  uniform positional strategy for $\yin$ that can guarantee execution of the plan of first moving the carriage from $s_1$ to  $s_2$ and then to $s_3$. 

On the other hand, however, if we do not assume any memory for either of the robots and restrict attention to positional strategies only, it seems that the partial observability deficiency of robot $\yin$ could now be used to ensure coordination that would guarantee achievement of the goal, namely by a joint positional strategy that prescribes \textsf{idle} to $\yin$ and \textsf{push} to $\yang$  at any of the locations $s_1$ and $s_2$. 
As noted earlier, such one-step coordination is difficult to justify when both robots have perfect information (complete observability) because then the two robots are in symmetric positions at location $s_1$, where the action profiles  (\textsf{push}, \textsf{idle}) and (\textsf{idle}, \textsf{push}) form a \emph{bad symmetry} in the local \WLC game at $s_1$ \cite{GorankoKR20}. To justify it, one has to look at the possible continuations of the play beyond the immediate outcomes.  
Here, though, it makes good sense as a protocol based on a common sense  principle saying ``\textit{If you do not see where you are, keep idling and leave it to those who can see to lead the way.}'' One can argue that this is a rational principle, and it is certainly one that can be adopted by a prior convention. 

However, there is also an alternative reasoning, leading to a different coordination solution, viz. with a pair of strategies that prescribe \textsf{push} to $\yin$ and \textsf{idle} to $\yang$ at any of the locations $s_1$ and $s_2$. 
That would guarantee immediate success starting from  $s_1$ and success in 2 steps  starting from $s_2$. But, then the question is: given that there are at least two different solutions of the coordination problem that prescribe different actions to $\yin$, whether and how the robots can coordinate on any such solution? 
We will look for an answer from the theory of rational coordination in \WLC games, as follows. 

\begin{enumerate}
\item 
\vadd{
 If a uniform positional strategy  for $\yin$ prescribes  \textsf{push} at each location $s_1$, $s_2$, then the matching strategies for $\yang$ are precisely those prescribing \textsf{idle} at location $s_1$ and any action at $s_2$. } 

\item 
 If a uniform positional strategy  for $\yin$ prescribes  \textsf{idle} at each of the locations $s_1$ and $s_2$, then the only suitable matching strategies for $\yang$  are those prescribing \textsf{push} at each of these locations.
\end{enumerate}

Figure \ref{fig:YinYang1} represents the  \WLC  game played on the choices of positional strategies for $\yin$ (left) and $\yang$ (right) restricted to  $s_1$ (1st action in the pair) and $s_2$ (2nd action in the pair) and only considering uniform strategies for $\yin$. 

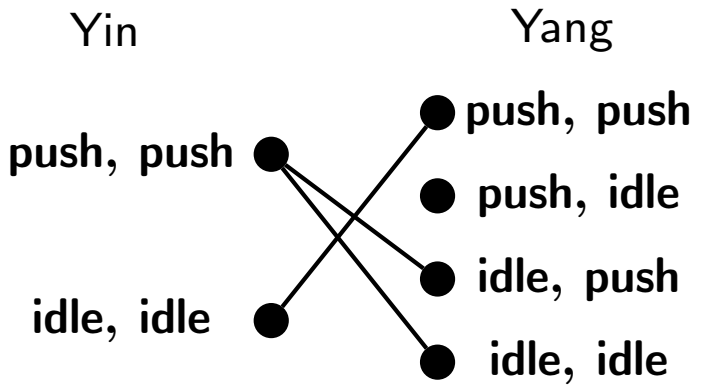
\begin{figure}[htb] 
%[scale = 0.2]
\begin{center}
\begin{tikzpicture}[game style A]

  \node at (-2,4) {\yin};  
  \node at (3.5,4) {\yang};
	\node at (0,0.5) [choice] (00) {};
	\node at (2,0) [choice] (20) {};
	\node at (2,1) [choice] (21) {};
	\node at (0,2.5) [choice] (02) {};
	\node at (2,2) [choice] (22) {};
	\node at (2,3) [choice] (23) {};		
	\draw[thick] (02) to (21);
	\draw[thick] (02) to (20);
	\draw[thick] (00) to (23);	
	\node at (-1.8,0.5) {\small\bf \textsf{idle}, \textsf{idle}};
	\node at (-1.8,2.5) {\small\bf \textsf{push}, \textsf{push}};		
	\node at (3.7,0) {\small\bf \textsf{idle}, \textsf{idle}};
	\node at (3.7,1) {\small\bf \textsf{idle}, \textsf{push}};
	\node at (3.7,2) {\small\bf \textsf{push}, \textsf{idle}};
	\node at (3.7,3) {\small\bf \textsf{push}, \textsf{push}};			
\end{tikzpicture} 
\end{center}
\caption{The \WLC  game on positional strategies at $s_1$ and $s_2$,  uniform for \yin.} 
\label{fig:YinYang1}
\end{figure}

Arguably,  the robots have no purely rational way to coordinate in the abstract \WLC  game here, though most (but not all!)  rational principles considered in \cite{GorankoKR20} would favour coordination on positional strategies prescribing for $\yin$  \textsf{push} at any of the locations $s_1$ and $s_2$, 
\vadd{and for $\yang$ prescribing \textsf{idle} at location $s_1$.}

\vadd{Now, suppose that  any memory-based strategies are allowed for  $\yin$, but only positional ones for $\yang$. 
Then there is a  joint strategy for both robots including a uniform and \emph{history-dependent} strategy for $\yin$ that can guarantee achieving the goal regardless of which of $s_1,s_2$ is starting (or, current) location: one that first prescribes to $\yin$ \textsf{push} and then \textsf{idle} in the next round, whereas it prescribes to $\yang$ \textsf{push} in both rounds. The question now is whether and how the two robots can actually coordinate on that joint strategy, if $\yin$ can choose between any of its memory-based strategies. I will leave the further exploration of this question to the interested reader, as there is a stronger  point to be made here, which avoids the need for coordination altogether.  
Indeed, assuming that memory-based strategies are allowed for  $\yin$, but only positional ones for $\yang$, then there are surely winning strategies for $\yin$, i.e., strategies succeeding when paired with \emph{any positional strategy for  $\yang$}.}   
Indeed, it is not difficult to check that such a winning uniform memory-based strategy for $\yin$ is any one that:  
\vadd{
\begin{itemize}
\item  prescribes \textsf{idle} at any of the locations $s_1$ and $s_2$ in the first round;

\item  then, if  $s_3$ has not been reached yet,  prescribes \textsf{push} at any of $s_1$ and $s_2$ in the 2nd round; 

\item  then, if  $s_3$ has not been reached yet,  prescribes  the same sequence of actions for the next 2 rounds and keeps repeating that until the goal is reached.  
\end{itemize}
}

Next, if both $\yin$ and $\yang$ can use memory-based strategies the coordination problem seems to become challenging again -- unless both robots adopt the meta-reasoning rule suggesting that $\yang$ should keep it as simple as possible and still only play a positional strategy, thus leaving it in the hands of $\yin$ to lead the play to a successful end with some surely winning uniform strategy as above.  

Lastly, note that if neither of $\yin$ and $\yang$ can distinguish $s_1$ and $s_2$ and have no memory, then the coordination problem becomes easier, again, because the  \WLC  game on positional strategies for both robots that are uniform at $s_1$ and $s_2$ has only one pair of uniform positional strategies that is winning in one step, viz. the one prescribing \textsf{idle} to $\yin$ and \textsf{push} to $\yang$. So, this choice profile of strategies is, arguably, a \emph{focal point} in that coordination game, as being the only one that guarantees the quickest coordination. For further details on the underlying reasoning in such cases, see  \cite{ecai2020,CoordBook2027}.

\medskip
In summary, the observations above indicate that partial observability can sometimes help the rational coordination without communication by imposing a more global reasoning, beyond the current state, and thus breaking some bad symmetries in the game. But, the same can be achieved by using memory, and the combination of the two can make the coordination problem rather challenging\footnote{This should not be surprising, because even the question of mere existence of a winning joint strategy in a CGM for agents with both partial observability (imperfect information) and unbounded memory (perfect recall) is algorithmically undecidable, as claimed in \cite{AHK-02} and formally proved in \cite{DBLP:journals/corr/DimaTiplea}.}. 
These ideas are left to a more systematic exploration in the future.

%%%%%%%%%%%%%%%%%%%%%%%%%%%%%%%%%%
%%%%%%%%%%%%%%%%%%%%%%%%%%%%%%%%%%
\section{Extending the logic \ATL with strategic coordination operators} 
\label{sec:ATLc} 
%%%%%%%%%%%%%%%%%%%%%%%%%%%%%%%%%%

%%%%%%%%%%%%%%%%%%%%%%%%%%%%%%%%%%
      \subsection{The extension \ATLc} 
\label{subsec:ATLc}
%%%%%%%%%%%%%%%%%%%%%%%%%%%%%%%%%%

I propose here a stronger reading of the strategic operator $\coal{\ }$ of \ATL, denoted by $\ccoal{\ }$, with $\ccoal{\coC} \gamma$ stating:
\begin{quote}
\textsl{The agents in the  coalition  $\coC$ can coordinate with certainty on some joint strategy that guarantees  the satisfaction of the goal $\gamma$.}  
\end{quote}

\vadd{ 
To make the semantics of \ATLc more precise, let me state explicitly what I mean by coordination on 
\emph{positional} strategies in a finite CGM.   
(What follows essentially applies to all CGMs and any kind of strategies, if we consider extending \WLC games by allowing  infinite sets of choices.)
Given a finite CGM $\cgm$, a state $s$ in it, a coalition $\coC$, and a goal $\gamma$,  
consider the \WLC game $G(\cgm,s,\coC,\gamma)$ for the set of agents $\coC$ where every such agent has as choices all (fully defined) positional strategies in $\cgm$ and the winning relation in $G(\cgm,s,\coC,\gamma)$ consists of all joint positional strategies for $\coC$ that guarantee satisfaction of $\gamma$ on all plays in $\cgm$ starting at $s$ and enabled by that joint strategy. Now, we can formally define $s\models\coalc{C} \gamma$ iff the agents in $\coC$ can coordinate in the game $G(\cgm,s,\coC,\gamma)$. 
Note that when $C$ is empty or a singleton, $\ccoal{C} \gamma$ is trivially equivalent to $\coal{C} \gamma$. 
So, the semantic clauses for the ``coordinated'' versions of all \ATL operators are obtained from those in Section \ref{subsec:ATL} by replacing ``\textit{there exists a joint strategy...}'' 
with ``\textit{the agents in $C$ can coordinate on some joint strategy...}''.  
Thus, for instance, $s\models\ccoal{C}\atlf \fo $ amounts to the agents in $C$ being able, according to the underlying coordination theory, to coordinate on  a joint strategy that guarantees eventually reaching a $\fo$-state. 
As for local goals, of the type $\X \fo$, one may equivalently take the local actions at $s$ of the given agent as its  choices in the respective \WLC game. 

The extension of \ATL obtained by adding the stronger operators $\ccoal{\ }$ will be denoted by \ATLc. 
}

\vadd{
As noted earlier, using \WLC games to define coordination on strategies, while conceptually simple and elegant, can be practically unfeasible because of the large number of choices (strategies) to consider. 

An alternative approach to define coordination on positional strategies would be to \emph{localise it} by reducing it to a series of local, one-shot coordinations, on joint actions at all states on the resulting play. That approach can be formalised by the following assumption,  
 stated in restriction to positional strategies.  

\begin{quote}
\textbf{Compositional coordination assumption (CCA)}
\textit{ A coalition of agents $C$ coordinates (globally) on a joint strategy $\Sigma_{C}$ 
for achieving a given goal from a given state $s$ in a given CGM $\cgm$ 
if and only if at each state of any play in $\cgm$ starting at $s$ and enabled by $\Sigma_{C}$ the agents in $C$ can coordinate locally on the joint action prescribed at that state by $\Sigma_{C}$.}  
\end{quote}
This assumption essentially hinges on two sub-assumptions, that: 

\begin{itemize}
\item[(i)] the agents in $C$ know/remember the joint strategy $\Sigma_{C}$ on which they have coordinated throughout any play enabled by $\Sigma_{C}$, and use it to coordinate on the respectively prescribed joint actions, 
and 

\item[(ii)] local coordinations on joint actions throughout all plays are composed to produce coordination on the respective strategies generated by these actions. 
\end{itemize}

Both assumptions are non-trivial and need to be analysed in further detail, which I leave to a future exploration. 

For example, applying (CCA), the truth of $\ccoal{C}\atlg \fo $ at a given state $s$ essentially amounts to existence of a joint strategy that admits a series of one-shot coordinations 
 to maintain the truth of $\fo$ 
at every state that may be reached during any play starting from $s$ and resulting from the coalition $C$ following that strategy. 
Respectively, the truth of $\ccoal{C} (\fo \atlu \fob) $ essentially requires a series of one-shot coordinations on joint actions to maintain the truth of $\fo$ until eventually reaching a $\fob$-state.   
In general,  however, the way that the joint actions prescribed locally by the coordinated joint strategy relate to any explicitly specified local goals may be more involved, so reducing the local coordinations to solving local \WLC games is non-trivial. 
  For instance, in the cases above, the local goals should involve not only maintaining the safety condition $\fo$ but also preserving the ability of the coalition to coordinate further, for as long as necessary, or forever. 
On the other hand, the actions in the first round of the coordination version of Rock-Paper-Scissors in Figure \ref{fig:RPS} are arbitrary, which can be interpreted as the truth being assigned as the local goal in the first round, for which the coordination is trivial. 

Note that the (CCA)-based semantics is generally different from the earlier given global one, and that  may be manifested in the difference of the validity status for some of the formula schemes discussed further. So, the (CCA) assumption was stated here mainly to make the notion of coordination of strategies more precise, but will not be explicitly used in what follows. 

In any case, the precise semantics of $\ccoal{\ }$ depends on the precise description of when a coalition of agents can coordinate in a given \WLC game representing their currently available choices of ``winning strategies''. 
As we will see further, that may essentially depend both on the underlying theory of coordination -- which here I simply take as being exogenously provided as the theory developed in \cite{lori2017,eumas,ecai2020,GorankoKR20,CoordBook2027} -- as well as on the specific CGM under consideration and the agents' observation abilities (perfect or partial) and their memory capacity (unbounded, bounded, or no memory), as discussed in Section \ref{sec:coordCGM}.  
}

It is known (cf. e.g. \cite{BGJ15,TLCSbook}) 
that memoryless strategies suffice for the semantics of \ATL formulae assuming perfect information, while that is no longer the case for  \ATL with imperfect information, nor for the full  \ATLs, nor even when conjunctions of simple temporalised formulae are allowed as goals, when some memory is needed to keep record of which goals have already been satisfied. 

Notably, memory is generally needed for the strategies in the semantics of \ATLc,
 in order to achieve coordination for goals in $\ccoal{\ }$ of the type 
$\atlf \fo $ and, more generally, $\fo \atlu \fob$. Indeed, consider the coordination version of Rock-Paper-Scissors depicted in Figure \ref{fig:RPS}, where the two players must coordinate in their choice in order to both win. 
The choices of actions are \textsf{r} for Rock,   \textsf{p} for Paper, and  \textsf{s} for Scissors. 
They can keep trying to coordinate until they succeed, if ever. 

\begin{figure}[htb] 
%[scale = 0.2]
\begin{center}
\begin{tikzpicture}[->,>=stealth',shorten >=1pt, auto, node distance=40mm,
%                    semithick]
                   thick]

  \tikzstyle{state}=[fill=white,draw=black,text=black]

  \node[state]         (0)                    {$s_0   \atop  \{ \textrm{Start} \}   $};
    \node[state]       (1) [right of=0] {$s_1  \atop \{ \Win  \} $};  

 \path 
  (0) edge    node    {${\atop \textsf{(r,r)}, \ \textsf{(p,p)}, \ \textsf{(s,s)}} $}  (1) 
 
 (0) edge [loop above] node  {${\atop \textsf{x,y} {\text{ for } \textsf{x}, \textsf{y} \in \{\textsf{r}, \textsf{p}, \textsf{s} \}, \ \textsf{x} \neq \textsf{y}}} $} (0)
 
    (1) edge [loop above] node  {${\atop \textsf{celebrate}} $}  (1);  
  
\end{tikzpicture}
\end{center}
\caption{A coordination version of Rock-Paper-Scissors that requires memory.} 
\label{fig:RPS}
\end{figure}
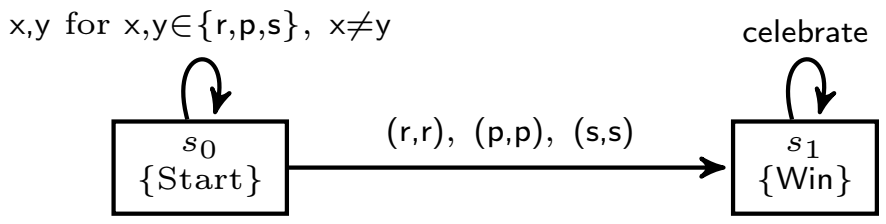

Clearly, it is not possible to coordinate on a joint positional strategy without any communication, because of the bad symmetries between positional strategies created by permutations of the three choices. However, if the players could use just a bit of memory, there is a simple solution of their coordination problem based on a purely rational reasoning in the respective repeated \WLC game  (cf.  \cite{ecai2020}) and leading to winning in at most 2 steps, as follows. 
\vadd{Each of them adopts a strategy that prescribes any choice in the first round. That can be a non-deterministic strategy, or any deterministic one.}  If in the first round the players make different choices, then in the 2nd round each of them is to choose the third action.  Here, the memory is only needed for them to remember the choices of both players in the 1st round, but the example can be easily generalised to a \WLC game of matching choices from $2k+1$ possible choices, where the players follow the rule to always choose only among choices not previously selected by either player,  
 which can be implemented by the players remembering the previously selected choices. 
Note that for this solution to work we need to consider strategies using memory taking into account the entire history of the play, including the action profiles, not only in the sequence of states in that history. 
 
 \smallskip 
In summary, I propose here a generic semantic framework rather than a complete semantic
theory.  The formal semantics of \ATLc  is yet to be fully explored. 

 \smallskip 
\vadd{
In all coordination arguments given hereafter, I will only apply a few very simple principles and observations about rational coordination discussed in \cite{GorankoKR20}: 
\begin{itemize}
\item[(i)] The agents cannot coordinate when the winning relation is empty.

\item[(ii)] 
An agent never makes a surely losing choice and always makes a surely winning choice whenever they have one (after ignoring all surely losing choices of the other agents). 

\item[(iii)] 
The agents can always coordinate when the winning relation contains exactly one winning profile, or when all choice profiles are winning. 

 \item[(iv)] 
The agents cannot guarantee coordination in ``structurally unsolvable'' \WLC games (cf.   \cite{GorankoKR20}), e.g. those with bad choice symmetries like the ``choice matching'' \WLC game below.
%
%\begin{figure}[htb] 
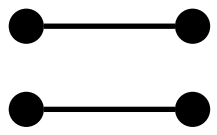
\begin{center}
%Ex1
		\begin{tikzpicture}[game style A] 
  \node at (0,2) [choice] (s0) {}; \node at (-2,2) [choice] (s4) {}; \node at (0,  1) [choice] (s1) {}; \node at (-2, 1) [choice] (s3) {};  
	\node at (-2, -0.5) (s2) {}; 
\draw[line width=1pt] (s4)  -- (s0); 
 \draw[line width=1pt] (s3) to (s1);
		\end{tikzpicture}  
\end{center}
%\end{figure}
\end{itemize}
}

%\vspace{-10mm} 

%%%%%%%%%%%%%%%%%%%%%%%%%%%%%%%%%%
      \subsection{Expressing claims about strategic abilities in \ATL and \ATLc} 
\label{subsec:ATLexamples}
%%%%%%%%%%%%%%%%%%%%%%%%%%%%%%%%%%

Now, I will give some examples of formalising statements about agents'  one-shot and long-term strategic abilities in \ATL, some of which are based on Example \ref{Ch7:ex:robots}. I leave it to the interested reader to verify that these are intuitively true at the respectively indicated states of the model in Figure \ref{Ch7:YinYang}. 
 
 First, here are some claims of one-shot strategic abilities, that amount to existence of suitable joint actions and coordination on them:  
  \begin{enumerate}
  \itemsep = 2pt
\item  \textit{If \yin\  has an action to ensure that an outcome state satisfying \textrm{Goal} is reached, 
 then \yang\  cannot prevent an outcome state satisfying \textrm{Goal}}: 
\[\coal{\yin} \atlx  \textrm{Goal}  \to \lnot \coal{\yang} \atlx  \lnot \textrm{Goal}\]
Intuitively, this should be true at every state not only at this model (where it is clearly true, as \yin\  does not have such an action at any state, except $s_3$) but at \emph{every} state of \emph{every} model. That is, the formula is \emph{logically valid}.

\item  \textit{None of the agents \yin\ and \yang\ has an action ensuring an outcome state satisfying $\textrm{Goal}$, but they have a joint action ensuring such an outcome}: 
\[\lnot \coal{\yin} \atlx \textrm{Goal}\, \land \lnot \coal{\yang} \atlx \textrm{Goal}\, \land \coal{\{\yin,\yang\}} 
\atlx \textrm{Goal}\]
 This is true in the example at each of the locations $s_1$ and $s_2$. 
 
\item  \textit{None of the agents \yin\ and \yang\ has an action ensuring an outcome state satisfying $\textrm{Goal}$, but they have a joint action \emph{on which they can coordinate without communication}, ensuring an outcome satisfying $\textrm{Goal}$}:  
\[\lnot \coal{\yin} \atlx \textrm{Goal}\, \land \lnot \coal{\yang} \atlx \textrm{Goal}\, \land \ccoal{\{\yin,\yang\}} \atlx  \textrm{Goal}\]
 This is still true at location $s_2$, but generally not at location $s_1$ (assuming perfect information), unless some additional assumptions are made, as discussed in Section \ref{sec:coordCGM}. 
\item  \textit{The agents \yin\ and \yang\ can coordinate on a joint action ensuring that at the outcome state they can again coordinate on a joint action ensuring an outcome satisfying $\textrm{Goal}$}:  
\[\ccoal{\{\yin,\yang\}} \atlx \ccoal{\{\yin,\yang\}} \atlx \textrm{Goal}\]
 This is now true at the location $s_1$, as discussed in Section \ref{sec:coordCGM}. 
\end{enumerate}

\medskip
Now, here are some claims of  long-term strategic abilities: 
  \begin{enumerate}
  
\item  \textit{The agents \yin\ and \yang\ have a joint strategy ensuring that 
 a state satisfying \textrm{Goal} will be eventually reached}:  
\[\coal{\{\yin,\yang\}} \F \textrm{Goal}\]
 This is true at all locations in the model in Figure \ref{Ch7:YinYang}. 

\item  \textit{The agents \yin\ and \yang\ can coordinate on a joint strategy ensuring that 
 a state satisfying \textrm{Goal} will be eventually reached}:  
\[\ccoal{\{\yin,\yang\}} \F \textrm{Goal}\]
 \vadd{
 As discussed in Section \ref{sec:coordCGM}, intuitively  this is true at locations $s_1$,  $s_2$, and  $s_3$ in the example, though under the formal semantics of  coordination of strategies, given in the previous section, this is not the case, because even at $s_2$ there are alternative joint strategies that do not prescribe (\textsf{idle},\textsf{push}) there but go via $s_1$. Moreover, if all joint strategies eventually leading to \textrm{Goal} are considered equally good, neither player has a surely winning strategy from $s_2$.  So, some additional common sense assumptions  have to be made in order to meaningfully resolve such cases, e.g., that the coalition prefers to reach the goal sooner, rather than later. Respectively, new coordination principles come up, e.g., 
 that if exactly one joint action at the current state starts a quickest winning joint strategy, the agents choose that joint action.  Another coordination principle that applies here 
 is a \emph{step-wise preference}: take the quickest route to the goal along which every step is itself coordinable. 
  Let us make these assumptions for the purpose of this example. 
Then, how about location $s_0$? An argument given there suggested an answer No, because the 
 robots cannot coordinate for certain  even to move the carriage out of that location. However, note that at $s_0$, the coalition $C=\{\yin,\yang\}$ 
has a \emph{unique} action profile ensuring satisfaction of the goal $\chi=\ccoal{C}\X \textsf{Goal}$, viz.,  
 (\textsf{idle},\textsf{push}), leading to the state $s_2$ where $\chi$ holds. Thus, the two robots can coordinate at $s_0$ on the unique joint strategy that guarantees success in two steps, hence 
 $\ccoal{C}\X \ccoal{C}\X \textsf{Goal}$ is true at $s_0$, and therefore, once the robots focus on their long term objective to eventually reach  \textsf{Goal}, rather than on the immediate one to leave location $s_0$, 
 $\ccoal{C}\F \textsf{Goal}$ becomes true at $s_0$, too. 
Note, however,  that this argument implicitly assumes that the robots want to coordinate on a joint strategy that would guarantee achieving their ultimate goal \emph{in the quickest possible way}, and we see that there is actually an essentially unique such strategy (modulo what it prescribes at $s_1$). This is a natural assumption, but it is not explicitly built into the goal, nor in the reasoning principles of guaranteed coordination in repeated \WLC games discussed in  \cite{ecai2020,CoordBook2027}, where agents try to coordinate gradually. In fact, sometimes a strategy for guaranteed coordination is not the same as the strategy for probabilistically fastest coordination (with shortest expected time until coordination). 
That is not the case here, but note that there are also slower options for coordinated successful joint strategies, e.g. to first move to $s_1$ with the unique action profile (\textsf{push},\textsf{idle}), and then apply from there a coordinated strategy to reach \textsf{Goal} described in Section \ref{sec:CGM-coordination}. Thus, unless we explicitly add time/efficiency of the joint strategy as a factor in the agents' reasoning when trying to coordinate, we cannot unequivocally justify the positive answer argued above. On this note, I leave this issue for further exploration in future work. 
}

   \item   \textit{If \yin\ has a strategy ensuring that the system eventually reaches a \textrm{Goal} state then  \yang\  does not have a strategy preventing forever the system from reaching a \textrm{Goal} state}: 
\[{ \coal{\yin} \F \textrm{Goal}  \to \lnot \coal{\yang } \G \lnot \textrm{Goal}}\]
It should be intuitively clear that this statement expresses an instance of a valid principle of \ATL. 
Indeed, this is the case. Moreover, it generalises to any pair of disjoint 
coalitions of agents $\coC$ and  $\coD$ 
for any goal $ \fo$, which then also implies the 
coordination version $\ccoal{}$: 
\[{ \ccoal{\coC} \F \fo  \to \lnot \ccoal{{\coD}} \G \lnot \fo }\]
In fact, this can be further strengthened by weakening the antecedent, as it still follows from the respective \ATL-validity: 
\[{ \coal{\coC} \F \fo  \to \lnot \ccoal{{\coD}} \G \lnot \fo }\]

 \item 
   \textit{If \yin\  has a strategy to stay forever in states satisfying \textrm{Safe} and has a strategy to eventually reach a state satisfying \textrm{Goal}, then \yin\ has a strategy to stay in  states satisfying \textrm{Safe} until a state satisfying \textrm{Goal} is reached.} 
\[{(\!\coal{\yin}\atlg \,\textrm{Safe} \land \coal{\yin}\atlf \,  \textrm{Goal}) 
\!\to\!  \coal{\yin} (\textrm{Safe} \, \atlu \, \textrm{Goal})}\] 
The formula above is not logically valid. Indeed, the strategies of \yin\  to keep the system in  \textrm{Safe}  states forever and to eventually reach a \textrm{Goal} state may be incompatible. A simple example is the following single-agent model, where the only agent is \yin\ and the formula above fails at state $s_0$. 
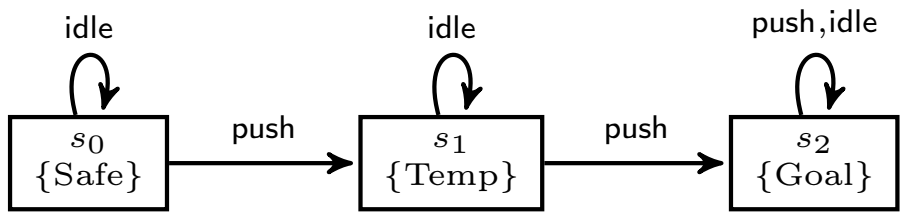
\begin{figure}[htb] 
%[scale = 0.2]
\begin{center}
\begin{tikzpicture}[->,>=stealth',shorten >=1pt, auto, node distance=24mm,
%                    semithick]
                   thick]

  \tikzstyle{state}=[fill=white,draw=black,text=black]

  \node[state]         (0)                    {$s_0   \atop  \{ \textrm{Safe} \}   $};
    \node[state]       (1) [right of=0] {$s_1  \atop \{ \textrm{Temp}  \} $};  
    \node[state]       (2) [right of=1] {$s_2  \atop \{ \textrm{Goal}  \} $};  

 \path 
 (0) edge    node {${\atop \textsf{push}} $} (1)
 
   (0) edge [loop above] node  {${\atop \textsf{idle}} $}  (0) 

 (1) edge    node {${\atop \textsf{push}} $} (2)
 
    (1) edge [loop above] node  {${\atop \textsf{idle}} $}  (1) 
 
   (2) edge [loop above] node  {${\atop  \textsf{push}, \textsf{idle}} $}  (2);   
  
\end{tikzpicture}
\end{center}
\caption{Example of incompatible strategies for \yin.} 
\label{Ch7:YinYang3}
\end{figure}

 \item   
  \textit{If \yin\  has a strategy to keep forever the system in states satisfying \textrm{Safe} and  \yang\ has a strategy to eventually reach a state satisfying \textrm{Goal}, then \yin\ and  \yang\ together have a strategy to stay in  states satisfying \textrm{Safe} until a state satisfying \textrm{Goal} is reached.} 
\[{ (\!\coal{\yin}\atlg \,\textrm{Safe}\; \land \coal{\yang}\atlf \,  \textrm{Goal})\!\to\!  
\coal{\{\yin, \yang\}} (\textrm{Safe} \, \atlu \, \textrm{Goal})}\] 

Since \yin\  and  \yang\ are distinct agents, the formula above is logically valid, unlike the previous one. Indeed, this is due to the independence of the actions of the two agents, and hence of their abilities to execute their respective strategies. 
\vadd{However, 
this formula is no longer valid when $\coal{}$ is replaced with the coordinated version $\ccoal{}$, 
unless the tasks  \textrm{Safe} and \textrm{Goal} are explicitly distributed amongst the two agents (which the formal semantics does not capture), for otherwise  \yin\  and  \yang\  may not be able to coordinate on the distribution of the tasks and therefore on their respective strategies. 
A falsifying model is given in Figure \ref{fig:counterexample5}, where at $s_0$ each of \yin\ and \yang\  chooses $\mathsf{E}$ or $\mathsf{O}$ and at all other states each agent has only the trivial action $\mathsf{I}$. 

\begin{figure}[htb]
\centering
\begin{tikzpicture}[
    >={Stealth[length=2.2mm]},
    st/.style={circle, draw, thick, minimum size=12mm, inner sep=1pt, align=center, font=\small},
    lab/.style={font=\scriptsize\sffamily, align=center},
    every loop/.style={min distance=9mm, looseness=7}
  ]
  % states
  \node[st] (s0) {$s_0$\\[-1pt]$\{\mathrm{Safe}\}$};
  \node[st, below left=13mm of s0] (qee) {$q_{ee}$\\[-1pt]$\{\mathrm{Safe}\}$};
  \node[st, below right =13mm of s0]               (qmix) {$q_{eo}$\\[-1pt]$\{\mathrm{Safe}\}$};

\node[st,  right=13mm of s0] (qoo) {$q_{oo}$\\[-1pt]$\{\,\}$};
  
  \node[st, left=13mm of qee] (z) {$z$\\[-1pt]$\{\mathrm{Safe}\}$};

  \node[st, right=13mm of qmix, minimum size=14mm] (g) {$g$\\[-1pt]$\{\mathrm{Safe},$\\[-2pt]$\mathrm{Goal}\}$};

  % transitions from s0
  \draw[->, thick] (s0) -- node[lab, above left=-1pt]  {(E,E)} (qee);
  \draw[->, thick] (s0) -- node[lab,  right=3pt]            {(E,O)\\(O,E)} (qmix);
  \draw[->, thick] (s0) -- node[lab, above] {(O,O)} (qoo);

  % forced transitions
  \draw[->, thick] (qee)  -- node[lab, above ]  {(I,I)} (z);
  \draw[->, thick] (qmix) -- node[lab, above ] {(I,I)} (g);
  \draw[->, thick] (qoo)  -- node[lab, right=2pt] {(I,I)} (g);

  % sink loops
  \draw[->, thick] (z) edge[loop left]  node[lab, left]  {(I,I)} (z);
  \draw[->, thick] (g) edge[loop right] node[lab, right] {(I,I)} (g);
\end{tikzpicture}
\caption{A CGM where the coordinated version of formula~(5) fails at $s_0$.} 
\label{fig:counterexample5}
\end{figure}
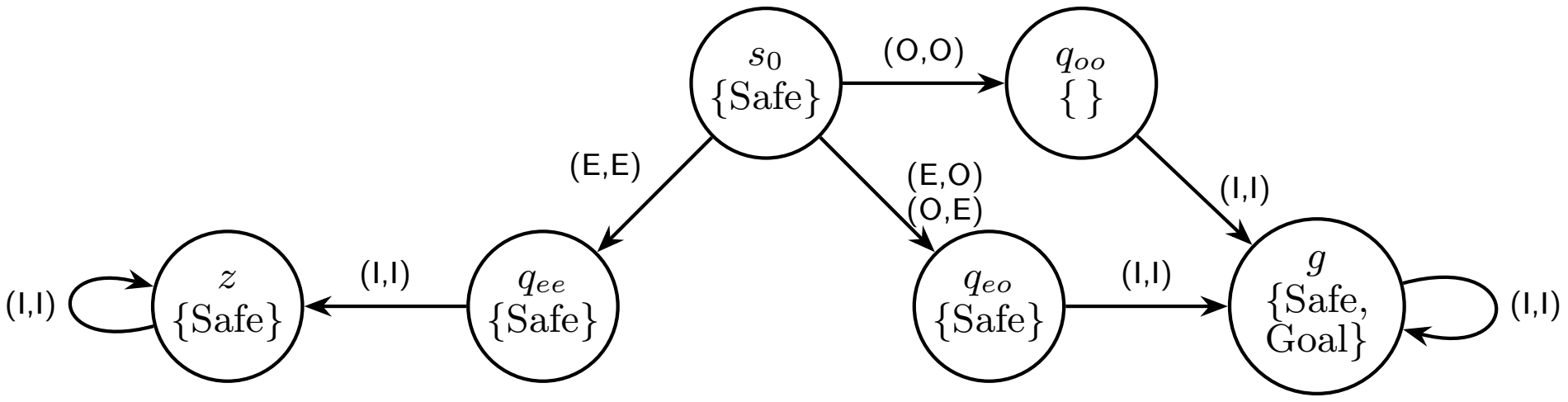
%
%\noindent
Note that: 
\begin{itemize}
  \item $\coal{\yin}\G\mathrm{Safe}$ holds at $s_0$ when \yin\ plays there $\mathsf{E}$; 
  \item $\coal{\yang}\F\mathrm{Goal}$ holds at $s_0$ when \yang\ plays $\mathsf{O}$; 
  
  \item for $\mathrm{Safe}\U\mathrm{Goal}$ to be satisfied, the play must go to $g$ passing through $q_{eo}$ 
 so the winning profiles at $s_0$ are exactly $(\mathsf{E},\mathsf{O})$ and $(\mathsf{O},\mathsf{E})$. 
\end{itemize}
These two profiles form a bad symmetry and the players cannot coordinate on either of them. Therefore: 
\[
s_0\models\coal{\yin}\G\mathrm{Safe}\wedge\coal{\yang}\F\mathrm{Goal}
\quad\text{but}\quad
s_0\not\models\coalc{\{\yin,\yang\}}(\mathrm{Safe}\U\mathrm{Goal}).
\]
See also the related discussion on Superadditivity in Section \ref{subsec:ATLaxioms}. 
} 
\end{enumerate}

%%%%%%%%%%%%%%%%%%%%%%%%%%%%%%%%%%%%%%%%%%
%%%%%%%%%%%%%%%%%%%%%%%%%%%%%%%%%%%%%%%%%%
\subsection{On the validities of \ATL and \ATLc}  
\label{subsec:ATLaxioms}
%%%%%%%%%%%%%%%%%%%%%%%%%%%%%%%%%%%%%%%%%%
%%%%%%%%%%%%%%%%%%%%%%%%%%%%%%%%%%%%%%%%%%

Validity and satisfiability in \ATLc are defined as expected: a formula is valid if it is true (in the respective semantics) at every state of every CGM; a formula is  satisfiable if it is true at some state of some CGM.  Formally: 
\begin{itemize}
\item \defstyle{(logically) valid}
 if $\cgm,s \models\fo$  
for \emph{every} CGM $\cgm$ and every state $s \in \cgm$.

\item  \defstyle{satisfiable}
if $\cgm,s \models\fo$  
for \emph{some} CGM $\cgm$ and a state $s \in \cgm$.
\end{itemize}

Hereafter, I will only consider the semantics of \ATLc with perfect information and using positional strategies. The semantics with imperfect information and with memory-based strategies are too complex to be treated properly in this paper and are left to future work.  
%

%\medskip
A natural question arising  now is how to capture the validities of \ATLc with an axiomatic system. 
A complete axiomatic system of the validities of \ATL (with the standard semantics of $\coal{}$) given in 
\cite{GorDrim06}  extends a complete axiomatic system for the  $\coal{}\atlx$-fragment 
(essentially Pauly's \CL \cite{Pauly01phd,Pauly02modal})  
with fixed point axioms for $\atlg$ and $\atlu$ and a $\coal{\emptyset} \atlg $-Necessitation rule. 
\vadd{Let us examine the validity of these axiom schemes and rules when applied to $\ccoal{}$, starting with those for CL.} 
\begin{description}
        \itemsep = 2pt
   
             \item[$\Agt$-Maximality:]           
            $\neg\coal{\emptyset}\atlx \neg\fo \to
            \coal{\Agt}\atlx \fo$.

This axiom says that the coalition of all agents $\Agt$ can act collectively to guarantee any goal that is satisfied in at least one outcome state. 

Note that the validity of this axiom presupposes that the coalition of all agents $\Agt$ can enforce any particular possible outcome state, which is generally not true when coordinated action is required, so the respective stronger version 
$\neg\coal{\emptyset}\atlx \neg\fo \to \ccoal{\Agt}\atlx \fo$ 
            is generally not valid. In fact, its truth at a state of a model claims precisely that the grand coalition of all agents $\Agt$ can win the respective \WLC game with winning relation consisting of those action profiles at that state which guarantee satisfaction of the goal $\fo$ at any resulting outcome state, assuming that at least one outcome state satisfying $\fo$ exists. 
            \vadd{For instance, the coordination problem at $s_1$ in the example on Fig. \ref{Ch7:YinYang} is a simple counterexample to the $\ccoal{}$ version of $\Agt$-Maximality.}   

             \item[Safety:]
$\neg \coal{C}\atlx \bot$
            
           No coalition can make $\bot$ true. 
           This, moreover, holds for $\ccoal{}$, too.         

             \item[Liveness:]
            $\coal{C}\atlx \top$           
            
            Every coalition has the ability to make  $\top$ true. 
            
            This is clearly true for $\ccoal{}$, too, as long as at any state of a CGM every agent has at least one action available, which is our definitional assumption.   
  
             \item[Superadditivity:]        
            For any $C_1, C_2 \subseteq \Agt$ such that $C_1 \cap C_2 = \emptyset$: 
\[(\coal{C_1}\atlx \fo_1 \land
            \coal{C_2}\atlx \fo_2) \to \coal{C_1 \cup
            C_2}\atlx (\fo_1 \land \fo_2)\] 
            This axiom scheme says that two disjoint coalitions, each of which has a joint action to guarantee satisfaction of their own goal, can join forces 
            (simply by each of them following their respective joint action)
            to guarantee satisfaction of both goals. 
\vadd{ 
The coordinated version:           
\[(\ccoal{C_1}\atlx \fo_1 \land \ccoal{C_2}\atlx \fo_2) \to \ccoal{C_1 \cup C_2}\atlx (\fo_1 \land \fo_2)\] 
may appear to be valid, too, because the agents in the union coalition $C_1 \cup C_2$ need not coordinate within the entire coalition,  but only within each of $C_1$ and $C_2$, which is ensured by the antecedent. In other words, $C_1 \cup C_2$ can coordinate on a joint strategy by combining the coordinated joint strategies of $C_1$ and $C_2$. 
 There is a catch here, though: for this to work, the joint coalition $C = C_1 \cup C_2$ must have already identified the sub-coalitions $C_1$ and $C_2$ and distributed the tasks $\fo_1$ and $\fo_2$ respectively to them. But, what if there is more than one way to represent the goal of $C$ as a conjunction of  two goals 
 $\fo_1$ and $\fo_2$, and more than one way  for $C$ to split into sub-coalitions $C_1$  and $C_2$ that can each coordinate to guarantee respectively  $\fo_1$ and $\fo_2$? The coordination problem now is lifted to the higher level of coordinating in the grand coalition on the distribution of the tasks to sub-coalitions. 
 Even in the simplest case, when $C_1$ and $C_2$ are singletons, the problem with their coordination within $C$ remains. For a very simple example, consider two players $\aga_1$ and $\aga_2$ whose actions are to choose an integer, say between 0 and 9 and the outcome is the pair of selected integers $(i_1,i_2)$. Surely, $\aga_1$ can (coordinate with itself to) ensure that at least one of the selected integers is even and, likewise, $\aga_2$ can (coordinate with itself to) ensure that at least one of the selected integers is odd. However, the coalition of both players cannot coordinate without communication or conventions to ensure that (at least) one of the selected integers is even and (at least) one of them is odd, unless these tasks are already distributed amongst them. 
 Thus, the coordinated version of Superadditivity generally fails. 
 } 
\end{description}

\vadd{ 
\smallskip
Now, consider the coordinated version of the \textbf{Monotonicity rule}:
\[
 \frac{\fo\to\psi}{\ccoal{C} \X\fo\to \ccoal{C} \X\psi}.
\]
It is easy to see how it may fail to preserve validity. Consider the 2-agent CGM 
$\cgm$ in Figure \ref{fig:MR}. 
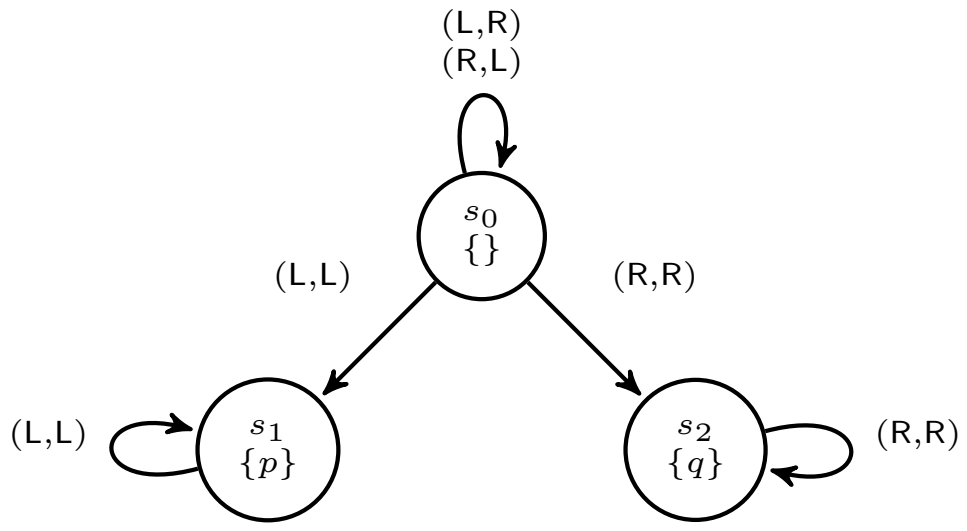
\begin{figure}[htb] %[scale = 0.2]
\begin{center}
\begin{tikzpicture}[->,>=stealth',shorten >=1pt,auto, node distance=20mm,
%                    semithick]
                   thick]

  \tikzstyle{every state}=[fill=white,draw=black,text=black]

    \node[state] (1)          {$s_0  \atop \{ \}   $}; 

  \node[state]         (11) [below left of=1] {$s_{1}  \atop \{ p\}  $};
  \node[state]         (12) [below right of=1] {$s_{2}  \atop \{ q \}  $};

  \path  

  (1) edge [loop above] node {$(\textsf{L},\textsf{R}) \atop (\textsf{R} ,\textsf{L} )$} (1)  
  
  (11) edge [loop left] node {$(\textsf{L},\textsf{L}) \atop  ~ $} (11)
  
    (12) edge [loop right] node {$(\textsf{R},\textsf{R}) \atop  ~ $} (12)

  (1) edge    [swap]    node  {$(\textsf{L},\textsf{L}) \atop  ~ $} (11)
 (1) edge      node {$(\textsf{R},\textsf{R}) \atop  ~ $} (12); 
 
\end{tikzpicture}
\end{center}
\caption{A CGM where the coordinated version of the Monotonicity rule is not sound.} 
\label{fig:MR}
\end{figure}
Let $\fo = p$, $\psi = p \lor q$ and let $C$ be the coalition consisting of both agents. 
Note that $\models p \to p \lor q$ and $\cgm, s_0 \models \ccoal{C} \X p$, because there is a unique pair of actions at $s_0 $ that ensures a $p$-outcome.  
However, $\cgm, s_0 \not\models \ccoal{C} \X (p \lor q)$ because the \WLC game associated with the two winning pairs of actions at $s_0 $ for $p \lor q$ is structurally unsolvable. 
Thus, $\cgm, s_0  \not\models  \ccoal{C} \X p \to \ccoal{C} \X (p \lor q)$.  
''
%\medskip
Still, note that the weaker \textbf{Equivalence rule} of inference remains sound: 
\[
 \frac{\fo\ifff \psi}{\ccoal{C} \X\fo \ifff \ccoal{C} \X\psi}.
\]
}

\vadd{
Now, consider the coordinated version of the derivable in \CL Coalition Monotonicity scheme
\[ \ccoal{C_1}\atlx \fo \to \ccoal{C_2}\atlx \fo \mbox{ whenever } C_1 \subseteq  C_2.\] 
Is it valid? Yes, if $C_1$ is empty (so, every action profile is winning), or if it is a singleton, as then the only player in $C_1$ has a surely winning choice which it can apply in any coalition, so the very simple coordination principle (called ``Surely Winning''  (SW) in \cite{GorankoKR20}) saying ``\textsf{If you have a surely winning action, choose one}'' readily solves it. 
In general, however, as we will see, the answer may depend on the underlying ``coordination theory'' applied by the agents when reasoning on how to coordinate on a successful joint action. 
Consider the 3-player CGM at the top of Figure \ref{fig:cm1}. 
\begin{figure}[htb]
\centering
\begin{tikzpicture}[>={Stealth[length=2.2mm]},every loop/.style={min distance=9mm,looseness=7}]
  \node[st] (s) {$s$\\[-1pt]$\{\,\}$};
  \node[st,below left=14mm and 22mm of s] (u) {$u$\\[-1pt]$\{p\}$};
  \node[st,below right=14mm and 22mm of s] (v) {$v$\\[-1pt]$\{\,\}$};
  \draw[->,thick] (s) -- node[lab,above left=-1pt] {(L,L,A)\\(L,L,B)\\(R,R,A)} (u);
  \draw[->,thick] (s) -- node[lab,above right=-1pt] {all other\\profiles} (v);
  \draw[->,thick] (u) edge[loop left] node[lab,left] {(I,I,I)} (u);
  \draw[->,thick] (v) edge[loop right] node[lab,right] {(I,I,I)}  (v);
\end{tikzpicture}

\vspace{4mm}
\begin{tikzpicture}[x=17mm,y=9mm]
  % G_{C1}: players 1,2
  \node[font=\small] at (0.5,2.6) {$G_{\{1,2\}}$};
  \node at (0,2.0) {\scriptsize 1}; \node at (1,2.0) {\scriptsize 2};
  \node[ch,label={[chl]left:$L$}] (a1) at (0,1) {}; \node[ch,label={[chl]left:$R$}] (b1) at (0,0) {};
  \node[ch,label={[chl]right:$L$}] (a2) at (1,1) {}; \node[ch,label={[chl]right:$R$}] (b2) at (1,0) {};
  \draw[w1] (a1)--(a2);
  % G_{C2}: players 1,2,3
  \begin{scope}[xshift=55mm]
  \node[font=\small] at (1,2.6) {$G_{\{1,2,3\}}$};
  \node at (0,2.0) {\scriptsize 1}; \node at (1,2.0) {\scriptsize 2}; \node at (2,2.0) {\scriptsize 3};
  \node[ch,label={[chl]left:$L$}] (A1) at (0,1) {}; \node[ch,label={[chl]left:$R$}] (B1) at (0,0) {};
  \node[ch] (A2) at (1,1) {}; \node[ch] (B2) at (1,0) {};
  \node[chl,above=1pt of A2] {$L$}; \node[chl,below=1pt of B2] {$R$};
  \node[ch,label={[chl]right:$A$}] (A3) at (2,1) {}; \node[ch,label={[chl]right:$B$}] (B3) at (2,0) {};
  \draw[w1] (A1)--(A2)--(A3);
  \draw[w2] (A1) to[bend left=10] (A2) -- (B3);
  \draw[w3] (B1)--(B2)--(A3);
  \end{scope}
\end{tikzpicture}
\caption{An example falsifying Coalition Monotonicity  under some natural assumptions.} 

\label{fig:cm1}
\end{figure}
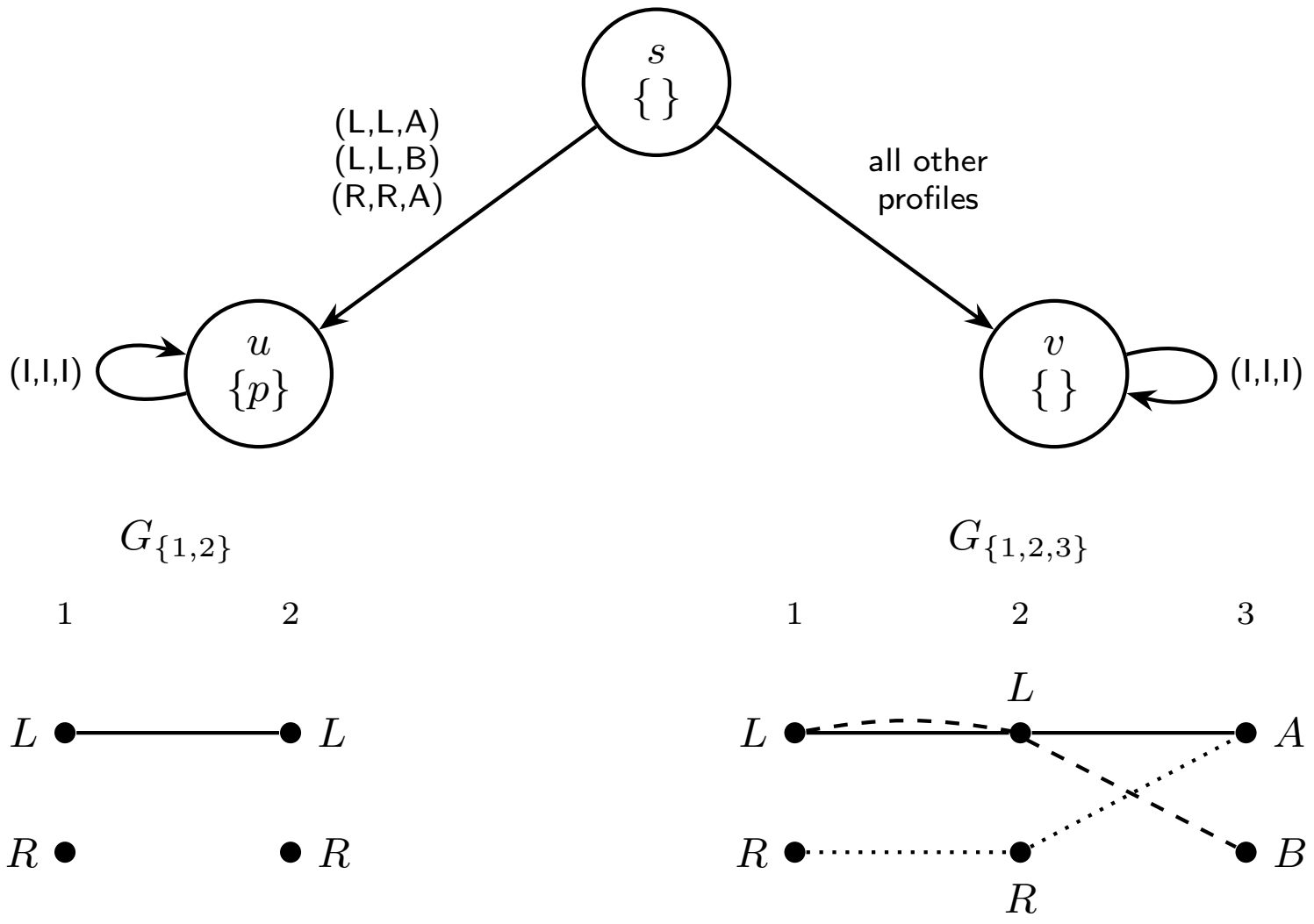

Let  $\Agt = \{1,2,3\}$ and let $C_1=\{1,2\}$, $C_2=\{1,2,3\}$.  
Note that: 
 \begin{enumerate}
\item $\cgm, s \models \ccoal{C_1}\atlx p$, because the respective one-shot \WLC game for that goal, given at the bottom left in the figure, is readily solved, as $(\textsf{L},\textsf{L})$ is the unique joint action for $C_1$ that guarantees success. 

\item However, arguably, $\cgm, s  \not\models  \ccoal{C_2}\atlx p$, because 
the grand coalition $C_2$ seems unable to coordinate on a successful action profile for all 3 agents, as there are 3 such action profiles, indicated in the 3-player \WLC game 
given at the bottom right in the figure and no player has a ``surely winning'' choice. 
So, there is no obvious purely rational coordination principle that can guide the 3 players to coordinate on any of them, by reasoning \emph{individually}. 

Still, the simple coordination principles (i)--(iv) listed in Section 
\ref{subsec:ATLc} do not formally decide this game and one can argue in favour of one or another solution, e.g. that if each of $1$ and $2$ choose  $\textsf{L}$ then they will coordinate no matter what $3$ chooses, but this reasoning requires additional non-trivial justification.
\end{enumerate}
 So, as stated above, the answer whether the Coalition Monotonicity scheme is valid in this example, or in general, remains subject to additional assumptions on the underlying coordination theory of the players, and I leave it open here. 
}

\medskip
\vadd{Now, let us look at the axioms for the long term temporal operators.} 

\begin{description}
        \itemsep = 2pt
\item[(FP$_{\atlg}$)]  $\coal{C} \atlg \fo \leftrightarrow \fo \wedge
\coal{C} \atlx \coal{C} \atlg \fo$.
This scheme says that $\coal{C} \atlg \fo$ is a fixed point of the operator $\Gamma^{\fo}_{\coal{} \atlg}$ defined as 
 $\Gamma^{\fo}_{\coal{} \atlg}(\theta): = \fo \wedge \coal{C} \atlx \theta$. 

 \vadd{
The coordinated version $\ccoal{C} \atlg \fo \leftrightarrow \fo \wedge
\ccoal{C} \atlx \ccoal{C} \atlg \fo$, however, is not valid, because the implication from right to left can fail. 
Consider the 2-agent CGM 
$\cgm$ in Figure \ref{fig:FPG}.  
\begin{figure}[htb] %[scale = 0.2]
\begin{center}
\begin{tikzpicture}[->,>=stealth',shorten >=1pt,auto, node distance=20mm,
%                    semithick]
                   thick]

  \tikzstyle{every state}=[fill=white,draw=black,text=black]

    \node[state] (1)          {$s_0  \atop \{ p \}   $}; 
  
  \node[state]         (11) [below left of=1] {$s_{1}  \atop \{ \}  $};
  \node[state]         (12) [below right of=1] {$s_{2}  \atop \{ p \}  $};

  \path  

  (1) edge   [swap] node {$(\textsf{Stay},\textsf{Go}) \atop (\textsf{Go} ,\textsf{Stay} )$} (11)  
  
  (11) edge [loop left] node {$(\textsf{Stay},\textsf{Stay}) \atop  ~ $} (11)
  
    (12) edge [loop right] node {$(\textsf{Stay},\textsf{Stay}) \atop  ~ $} (12)

  (1) edge [loop above] node  {$~ \atop (\textsf{Stay},\textsf{Stay}) $} (1)
  
 (1) edge      node {$(\textsf{Go},\textsf{Go}) \atop  ~ $} (12); 
 
\end{tikzpicture}
\end{center}
\caption{A CGM where the coordinated version of the scheme FP$_{\atlg}$ fails.} 
\label{fig:FPG}
\end{figure}
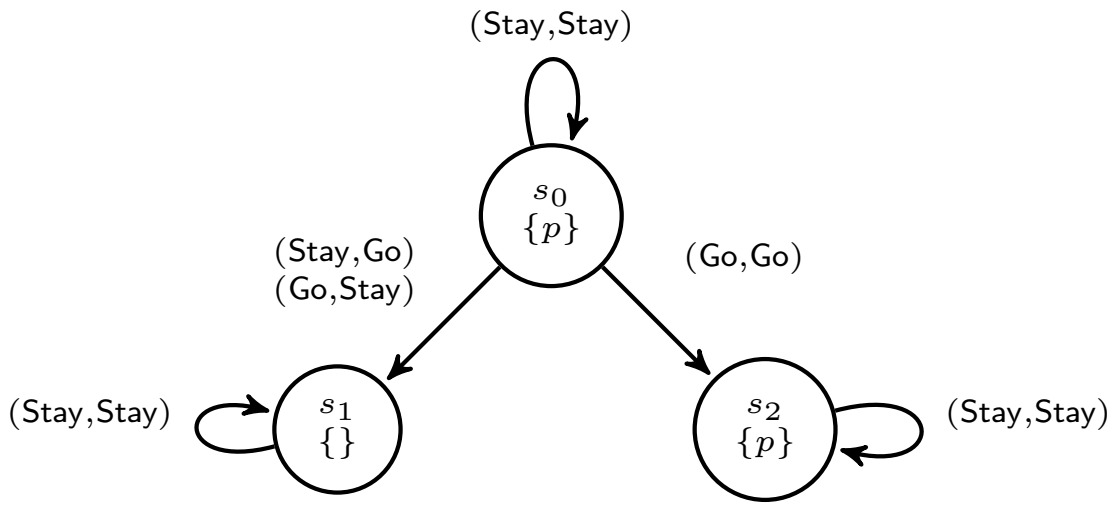

Let $C$ be the coalition consisting of both agents. 
Note that: 
\begin{enumerate}
\item $\cgm, s_0  \not\models  \ccoal{C} \G p$, because there are two sets of positional strategies that ensure the truth of $p$ forever -- one prescribing $(\textsf{Stay},\textsf{Stay})$  at $s_0$, the other prescribing there $(\textsf{Go},\textsf{Go})$ -- and $C$ cannot coordinate on either of them, unless some additional coordinating assumptions are made. 

\item Clearly,   $\cgm, s_1  \not\models  \ccoal{C} \G p$ and $\cgm, s_2  \models  \ccoal{C} \G p$. 

\item Thus, $s_2$ is the only state where $\ccoal{C} \G p$ is true, and $C$ can trivially coordinate at 
$s_0$ to reach $s_2$ with the only successful action profile $(\textsf{Go},\textsf{Go})$. 
Therefore,  $\cgm, s_0  \models p \land  \ccoal{C} \X \ccoal{C} \G p$. 

Thus,  $\cgm, s_0  \not\models p \land  \ccoal{C} \X \ccoal{C} \G p \to \ccoal{C} \G p$.

\end{enumerate}
}

\smallskip
\vadd{
The question whether the coordinated version of the converse implication, 
$\ccoal{C} \atlg \fo \rightarrow (\fo \wedge \ccoal{C} \atlx \ccoal{C} \atlg \fo)$ 
 is valid turns out to be more subtle, as that apparently depends both on the precise semantics of  $\ccoal{C} \atlg$ and on the underlying theory of coordination that governs the agents' reasoning.  Like in the case of the Coalition Monotonicity scheme discussed above, under some natural assumptions that implication fails, too, but under others it may remain valid. So, I will leave this question open for future analysis. }

 \smallskip
 \item[(FP$_{\mathcal{U}}$)]
$\coal{C}( \fob \atlu \fo) \leftrightarrow
\fo \vee (\fob \wedge
\coal{C} \atlx
\coal{C} (\fob \atlu \fo))$. 
This says that $\coal{C}( \fob \atlu \fo)$ is a fixed point of the operator 
  $\Gamma^{\psi,\fo}_{\coal{}\atlu}$ defined as 
  $\Gamma^{\psi,\fo}_{\coal{}\atlu}(\theta): = \fo \lor (\psi \land \coal{C} \atlx \theta)$.

 \vadd{
 The coordinated version 
$\ccoal{C} (\fob \atlu \fo) \leftrightarrow
\fo \vee (\fob \wedge
\ccoal{C} \atlx
\ccoal{C} (\fob \atlu \fo ))$  
fails, too, shown by the following argument, similar to that for FP$_{\mathcal{G}}$. 

Modify the model in  Figure \ref{fig:FPG} by making  $q$ true at $s_2$ and only there. 
 Then: 
 
 \begin{enumerate}
\item The only joint positional strategies that can make $p \atlu q$ true on every play starting from $s_0$ enabled by them are those prescribing $(\textsf{Go},\textsf{Go})$ at $s_0$, hence 
the coalition $C$ of both agents can trivially coordinate there. 

Hence,  
  $\cgm, s_0  \models \ccoal{C} (p \atlu q)$. 
  
  \item Clearly,   $\cgm, s_1  \not\models  \ccoal{C} (p \atlu q)$ and $\cgm, s_2  \models \ccoal{C} (p \atlu q)$. 

  \item 
Therefore, there are two sets of positional strategies that can lead from $s_0$ to a state where 
$\ccoal{C} (p \atlu q)$ holds -- one prescribing $(\textsf{Stay},\textsf{Stay})$ at $s_0$, the other prescribing  $(\textsf{Go},\textsf{Go})$ there -- and $C$ cannot coordinate on either of them, unless some additional coordinating assumptions are made.  

Thus,  $\cgm, s_0  \not\models q  \lor (p \land  \ccoal{C} \X \ccoal{C} (p \atlu q))$.

Hence, 
$\cgm, s_0  \not\models \ccoal{C} (p \atlu q) \to 
(q  \lor (p \land  \ccoal{C} \X \ccoal{C} (p \atlu q)))$.

\end{enumerate}
} 

%\smallskip
\vadd{
As in the case of 
FP$_{\atlg}$, 
 the answer to the question whether the converse implication, 
$(q  \lor (p \land  \ccoal{C} \X \ccoal{C} (p \atlu q))) \to \ccoal{C} (p \atlu q)$ 
is valid depends on some further assumptions and I leave it open for future analysis. 
}

\smallskip 
\item[(GFP$_{\atlg}$)]
$\coal{\emptyset}
\atlg (\theta \rightarrow (\fo
\wedge \coal{C}
\atlx \theta ))\rightarrow \coal{\emptyset}
\atlg (\theta \rightarrow \coal{C} \atlg \fo )$. 
This scheme says that $\coal{C} \atlg \fo$ is the (set theoretically) greatest post-fixed point of the operator 
$\Gamma^{\fo}_{\coal{} \atlg}$. Equivalently, it is its logically weakest post-fixed point.

\vadd{
The coordinated version (recalling that $\ccoal{\emptyset}$ and  $\coal{\emptyset}$ are equivalent) is
\[\coal{\emptyset} \atlg (\theta \rightarrow (\fo
\wedge \ccoal{C} \atlx \theta )) 
\rightarrow \coal{\emptyset}
\atlg (\theta \rightarrow \ccoal{C} \atlg \fo ). 
\]
A similar argument as before shows that this scheme is not valid, either. 
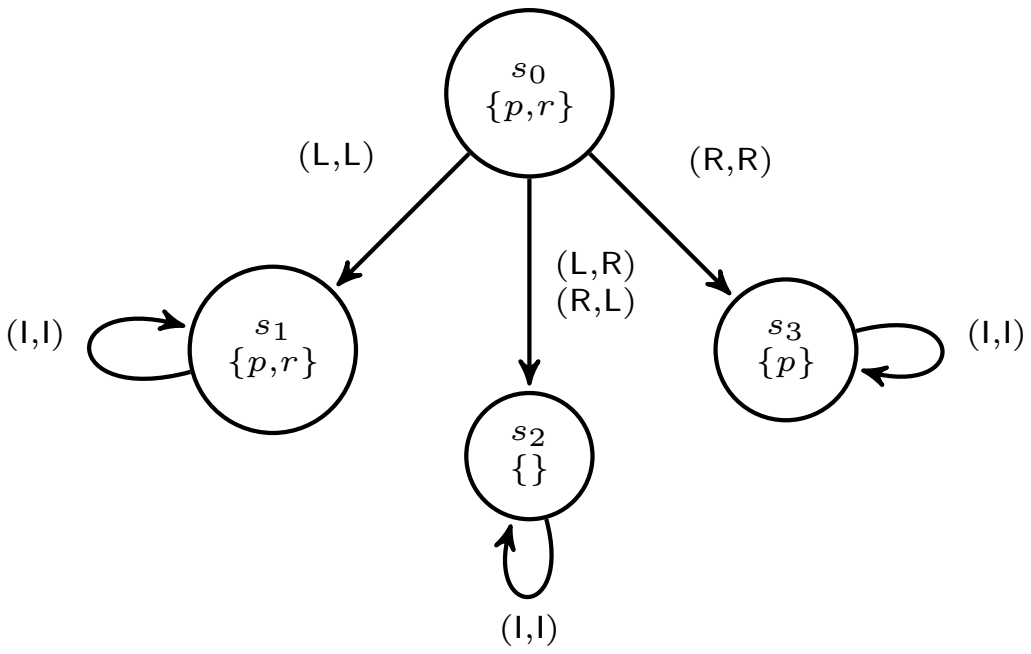
\begin{figure}[htb] %[scale = 0.2]
\begin{center}
\begin{tikzpicture}[->,>=stealth',shorten >=1pt,auto, node distance=24mm,
%                    semithick]
                   thick]

  \tikzstyle{every state}=[fill=white,draw=black,text=black]

    \node[state] (1)          {$s_0  \atop \{p,r \}   $}; 
  
  \node[state]         (11) [below left of=1] {$s_{1}  \atop \{ p,r \}  $};
  \node[state]         (12) [below   of=1] {$s_{2}  \atop \{ \}  $};
  \node[state]         (13) [below right of=1] {$s_{3}  \atop \{ p \}  $};
  
  \path

  (1) edge    [swap]    node  {$(\textsf{L},\textsf{L}) \atop  ~ $} (11)
  (1) edge  node {$(\textsf{L},\textsf{R}) \atop (\textsf{R} ,\textsf{L} )$} (12)  
   (1) edge     node {$(\textsf{R},\textsf{R}) \atop  ~ $} (13)
  
  (11) edge [loop left] node {$(\textsf{I},\textsf{I}) \atop  ~ $} (11)
  
    (12) edge [loop below] node {$(\textsf{I},\textsf{I}) \atop  ~ $} (12)
  
    (13) edge [loop right] node {$(\textsf{I},\textsf{I}) \atop  ~ $} (13); 
\end{tikzpicture}
\end{center}
\caption{A CGM falsifying the coordinated version of the scheme GFP$_{\atlg}$.} 
\label{fig:GFPG}
\end{figure}
Consider the 2-agent CGM $\cgm$ in Figure \ref{fig:GFPG}.  
Let $C$ be the coalition consisting of both agents. 
Note that: 
\begin{enumerate}

\item Clearly, $\cgm, s_1  \models p \wedge \ccoal{C} \atlx r$.  Also,  
$\cgm, s_0  \models p \wedge \ccoal{C} \atlx r$ because $C$ can trivially coordinate at 
$s_0$ to reach $s_1$ with the only successful action profile $(\textsf{L},\textsf{L})$. 
Therefore, $\cgm, s_0  \models \coal{\emptyset} \atlg (r \rightarrow (p \wedge \ccoal{C} \atlx r))$. 

\item $\cgm, s_0  \not\models  \ccoal{C} \G p$, because there are two sets of positional strategies that ensure the truth of $p$ forever -- one prescribing $(\textsf{L},\textsf{L})$  at $s_0$, the other prescribing there $(\textsf{R},\textsf{R})$ -- and $C$ cannot coordinate on either of them, unless some additional coordinating assumptions are made. 

Thus, $\cgm, s_0  \not\models r \to  \ccoal{C} \G p$, hence 
 $\cgm, s_0  \not\models \coal{\emptyset} \atlg (r \to  \ccoal{C} \G p)$. 

\item 
Therefore,   $\cgm, s_0  \not\models 
\coal{\emptyset} \atlg (r \rightarrow (p \wedge \ccoal{C} \atlx r)) 
\to 
\coal{\emptyset} \atlg (r \to  \ccoal{C} \G p)$. 

\end{enumerate}
}

\smallskip 
\item[(LFP$_{\mathcal{U}}$)]
$\coal{\emptyset}
\atlg ((\fo \vee (\fob \wedge \coal{C} \atlx
\theta ))\rightarrow \theta )\rightarrow
\coal{\emptyset} \atlg
(\coal{C} (\fob\atlu \fo)  \rightarrow \theta )$. 

This scheme says that $\coal{C}( \fob \atlu \fo)$ is the least pre-fixed point of the operator 
  $\Gamma^{\fob,\fo}_{\coal{}\atlu}$. Equivalently, it is its logically strongest pre-fixed point.

\vadd{
The coordinated version 
(again, recall that $\ccoal{\emptyset}$ and  $\coal{\emptyset}$ are equivalent) 
is
\[\coal{\emptyset} \atlg ((\fo \vee (\fob \wedge \ccoal{C} \atlx \theta ))\rightarrow \theta )
\rightarrow
\coal{\emptyset} \atlg (\ccoal{C} (\fob\atlu \fo)  \rightarrow \theta ).
\] 
A similar argument as before shows that this scheme is not valid, either. 
Consider the CGM 
$\cgm$ in Figure \ref{fig:GFPG} with a re-defined labelling as follows. 
$\Lb(s_0) = \{q\}, \Lb(s_1) = \{p,r\}, \Lb(s_2) = \emptyset, \Lb(s_3) = \{q,r\}$. 

Let $C$ be the coalition consisting of both agents. 
Then: 
\begin{enumerate}

\item  $\cgm, s_0  \models \ccoal{C}  (q \atlu p)$ because $C$ can coordinate at 
$s_0$ to reach $s_1$ with the only successful action profile $(\textsf{L},\textsf{L})$. 

\item 
So, $\cgm, s_0 \not\models \ccoal{C}  (q \atlu p) \to r$, 
hence  $\cgm, s_0  \not\models \coal{\emptyset} \atlg (\ccoal{C}  (q \atlu p) \to r)$.

\item $\cgm, s_0  \not\models  \ccoal{C} \X r$, because there are two sets of positional strategies that ensure the truth of $\X r$ at $ s_0$ -- one prescribing $(\textsf{L},\textsf{L})$  at $s_0$, the other prescribing there $(\textsf{R},\textsf{R})$ -- and $C$ cannot coordinate on either of them, unless some additional coordinating assumptions are made. 

\item  
Thus, the states where $p \vee (q \wedge \ccoal{C} \X r)$ 
is true are  $s_1$ and  $s_3$, hence 
$\cgm \models (p \vee (q \wedge \ccoal{C} \X r)) \to r$.

\item  
Then, $\cgm, s_0  \models \coal{\emptyset} \atlg ((p \vee (q \wedge \ccoal{C} \X r)) \to r)$. 

\item It follows from (2) and (5)  that 

$\cgm, s_0  \not\models  
 \coal{\emptyset} \atlg ((p \vee (q \wedge \ccoal{C} \X r)) \to r)
\to 
\coal{\emptyset} \atlg (\ccoal{C}  (q \atlu p) \to r)$

\end{enumerate}
}
  
\end{description}

\vadd{
Essentially, the common reason for the failure of all fixed-point axioms above is that 
the operator $ \ccoal{C} \X$ is not monotone, so the Knaster--Tarski theorem is not applicable to the coordinated versions of the operators $\ccoal{C} \atlg $  and  $\ccoal{C} \atlu $. 
} 

\smallskip
Lastly, the additional inference rule for \ATL over \CL is \alert{$\coal{\emptyset} \atlg $-Necessitation} 
\[
\frac{\fo }{
\coal{\emptyset} \atlg \fo }.
\]
This rule is clearly sound for $\ccoal{}$, too.                 

\smallskip
\vadd{
In summary, in the semantics for  \ATLc  based on positional strategies as defined in 
Section \ref{subsec:ATLc}, all axioms for \ATL, except for Safety and Liveness, become invalid under very simple, common-sense observations about when players can coordinate their actions and strategies without communication. 
Also, the rules MP and  $\coal{\emptyset}\atlg$-Necessitation remain sound, but the Monotonicity rule becomes unsound and must be weakened to the sound Equivalence rule.   

Consequently, while the axiomatic system for \ATL outlined above was proven  in \cite{GorDrim06} to be sound and complete for the validities in the standard semantics of \ATL, obtaining a complete axiomatization for \ATLc, even in the seemingly easiest case of perfect information, positional strategies, with or without the assumption (CCA), seems to be a challenging problem, left for future exploration. Likewise, the questions whether  \ATLc  with that semantics has the finite model property and whether validities in it are algorithmically decidable are  left currently open.  
}

As for the model checking problem, it was shown  for \ATL (assuming perfect information and in finite, explicitly represented CGMs) to be PTime-decidable in \cite{AHK-02}. The respective problem for \ATLc is yet to be explored,  in the various cases of agents' observation abilities and memory.

%%%%%%%%%%%%%%%%%%
\section{Concluding remarks}
\label{sec.conc}
%%%%%%%%%%%%%%%%%%

In this paper I have started exploring the question of when and how a coalition of rational agents can guarantee coordination of the agents' individual strategies for achieving a given coalitional goal in concurrent game models, without the agents in the coalition being able to communicate. This question can be stated in terms of solving associated pure \WLC  games and can be suitably formalised in some formal logical systems designed for reasoning about such abilities of agents.  One of the most popular such logical systems is \ATL, a coordination-based version of which, \ATLc, is  introduced and discussed here. 
Of the many open questions that arise from the present study, the most important ones include: 

\begin{itemize}
\item Extensions of the theory of rational coordination without communication to the cases where the agents' choices are not primitive objects but represent strategies of these agents, under various assumptions about the agents' knowledge, observation abilities, memory, and abilities to communicate with the others. 

\item Exploring the alternative extensions of the formal semantics of \ATL to \ATLc  to cover each of these cases, as well as identifying the basic valid principles and developing algorithmic methods for solving the model checking and satisfiability problems in the cases mentioned above.   

\item In particular, is there an alternative natural semantics of the coordinated versions of the long-term temporal operators that would restore fixed-point characterisations of these operators  like those in the standard semantics of \ATL? 

\end{itemize}

\section{Acknowledgements} 
I thank Fengkui Ju and the anonymous reviewer for some useful comments and corrections. 
I also acknowledge the very helpful use of ChatGPT and Claude for producing some of the figures and examples, for comprehensive proofreading of several versions of this paper, and for identifying several essential mistakes and other glitches, whose correction substantially improved the final version.

\end{document}